%% file: main.tex
\pdfoutput=1
\documentclass[sigconf,nonacm]{acmart}

\renewcommand\footnotetextcopyrightpermission[1]{}
\usepackage{array}
\usepackage{tikz}
\usetikzlibrary{positioning,arrows.meta,fit,backgrounds}
\usepackage{pifont}
\usepackage{subcaption}
\usepackage{xspace}
\usepackage{enumitem}

\newcommand{\F}{\mathbb{F}}
\newcommand{\E}{\mathbb{E}}
\newcommand{\ind}{\mathbf{1}}
\newcommand{\A}{\mathsf{A}}
\newcommand{\B}{\mathsf{B}}
\newcommand{\I}{\mathcal{F}_{\mathrm{join}}}
\newcommand{\DDH}{\operatorname{Adv}^{+}_{\mathrm{DDH}}}
\newcommand{\eps}{\varepsilon}
\newcommand{\im}{\operatorname{im}}
\newcommand{\cmark}{\ding{51}}
\newcommand{\xmark}{\ding{55}}
\newcommand{\ScalePSI}{\textsc{ScalePSI}\xspace}

\begin{document}

\title{ScalePSI: Maliciously Secure Authenticated Circuit-PSI with Hidden Intersection Cardinality}

\author{Zhiyi Li}
\affiliation{%
  \institution{Zhejiang University}
  \city{Hangzhou}
  \country{China}
}
\email{litchili@zju.edu.cn}

\author{Tianpei Lu}
\authornote{Corresponding author.}
\affiliation{%
  \institution{Zhejiang University}
  \city{Hangzhou}
  \country{China}
}
\email{lutianpei@zju.edu.cn}

\author{Zhan Qin}
\affiliation{%
  \institution{Zhejiang University}
  \city{Hangzhou}
  \country{China}
}
\email{qinzhan@zju.edu.cn}

\author{Yuejin Du}
\affiliation{%
  \institution{Zhejiang University}
  \city{Hangzhou}
  \country{China}
}
\email{du_yuejin@zju.edu.cn}

\author{Kui Ren}
\affiliation{%
  \institution{Zhejiang University}
  \city{Hangzhou}
  \country{China}
}
\email{kuiren@zju.edu.cn}

\renewcommand{\shortauthors}{Z. Li et al.}

\begin{abstract}
Circuit private set intersection (Circuit-PSI) enables two parties to compute an arbitrary function over the intersection of their private sets while keeping matching items secret. Existing dedicated two-party maliciously secure Circuit-PSI protocols, including McPSI (PETS'25) and SH-DOPRF (ACM~CCS'26), decide matches by comparing shuffled oblivious PRF labels in the clear and thus reveal the exact intersection cardinality $|X\cap Y|$ to both parties, even when the downstream circuit releases only a single threshold bit such as $\ind\{|X\cap Y|\ge\tau\}$.

We present \ScalePSI, to our knowledge the first dedicated two-party maliciously secure Circuit-PSI protocol that hides intersection cardinality while delivering SPDZ-authenticated secret shares of matched keys and binary match indicators in Alice's original input order. \ScalePSI encodes each database bucket as a polynomial evaluated across many private query slots using a single shared vector of masked coefficients, extracts secret match flags via a five-layer full-field zero test, and certifies query placement, database roots, and private return routing via three compact algebraic checks. We prove single-session static malicious security with abort under DDH in the programmable random-oracle model by tracking the joint surviving mass of reused authentication keys under selective abort and smoothing the output MAC key via dual-group universal hashing, with core algebraic and compositional lemmas mechanized in Lean~4.

In our C++20 evaluation at $n=2^{16}$, \ScalePSI sends 14.87~MB online ($58.3\%$ less than McPSI and $88.5\%$ less than SH-DOPRF) and completes the online phase in 1.09~s (LAN), 3.09~s (100~Mbps WAN), and 5.18~s (50~Mbps WAN), achieving a $2.22\times$--$2.87\times$ online speedup over McPSI across 10 trials and outperforming semi-honest VOLE-PSI (EUROCRYPT'21) on LAN (1.09 vs.\ 1.37~s). Its dealer-free preprocessing finishes $6.0\times$--$7.9\times$ faster than McPSI across $n\in\{2^{10},2^{12},2^{14}\}$, and completes at $n=2^{16}$ in 137.1~s within 2.81~GiB peak memory per party.
\end{abstract}




\maketitle

\input{sections/sec1_intro}
\input{sections/sec2_model}
\input{sections/sec3_online}
\input{sections/sec4_offline}
\input{sections/sec5_security}
\input{sections/sec6_eval}
\input{sections/sec7_conclusion}

\bibliographystyle{ACM-Reference-Format}
\bibliography{refs}

\appendix
\input{sections/app_proofs}

\end{document}

%% file: sections/sec1_intro.tex
\section{Introduction}\label{sec:intro}

Consider two medical centers deciding whether to launch a joint clinical study only if at least $\tau=100$ patients appear in both registries. They agree to release a single decision bit, $\ind\{|X\cap Y|\ge 100\}$, keeping every patient record and the exact overlap count private. If the underlying set-intersection protocol exposes $|X\cap Y|$, both hospitals immediately distinguish a single overlapping patient from 99, even though the agreed policy output is identical; padding the output afterward cannot undo a disclosure made during matching.

Circuit private set intersection (Circuit-PSI) enables two parties with private sets $X$ and $Y$ to obtain secret shares of the intersection so that a downstream secure computation evaluates an arbitrary function over matched records. Semi-honest Circuit-PSI has achieved linear communication through batched programmable OPRFs and oblivious key--value stores~\cite{psty,cgs,rs}. Extending Circuit-PSI to \emph{malicious security} with SPDZ-authenticated output shares~\cite{spdz}, however, remains challenging. Two recent dedicated protocols, McPSI~\cite{yang} (PETS'25) and SH-DOPRF~\cite{sh} (ACM~CCS'26), rely on shuffled distributed OPRFs and decide membership by comparing shuffled pseudorandom tags in the clear prior to secret-shared computation. Shuffling conceals which item produced each tag, yet comparing two shuffled lists immediately exposes how many tags match. Both protocols therefore leak $|X\cap Y|$ by construction~\cite[Fig.~7]{yang},~\cite[Sec.~4.2]{sh}. Generic malicious two-party computation such as MP-SPDZ MASCOT~\cite{mascot,mpspdz} can hide the count via oblivious sorting, at orders-of-magnitude higher communication and round complexity (667~GB and 31 minutes already at $n=1{,}024$).

\paragraph{Our Result}
We present \ScalePSI, to our knowledge the first dedicated two-party maliciously secure Circuit-PSI protocol that hides intersection cardinality while delivering SPDZ-authenticated shares in Alice's original input order. Given distinct nonzero keys $X=(x_i)_{i<n}$ and $Y=(y_i)_{i<n}$ over $\F_{2^{128}}$, \ScalePSI outputs SPDZ-authenticated shares of the matched-key vector $Z=(Z_i)_{i<n}$ together with its companion binary match indicators $f^*=(f_i^*)_{i<n}$,
\begin{equation}\label{eq:intro-out}
  f_i^* = \ind\{x_i\in Y\},\qquad
  Z_i = x_i f_i^* = \begin{cases}
    x_i & \text{if } x_i \in Y,\\
    0   & \text{otherwise},
  \end{cases}
\end{equation}
under an additively shared SPDZ MAC key $\omega_\A+\omega_\B$. Every input row maps to one authenticated output row, keeping match positions and the intersection count hidden until the downstream circuit explicitly opens its authorized result (such as a binary threshold test on $[f_i^*]$ or a row-aligned weighted sum).

\subsection{Technical Overview}\label{sec:overview}

Moving set-membership comparisons completely inside maliciously secure secret-shared arithmetic creates two core challenges: avoiding prohibitive online communication and zero-knowledge proof overhead when evaluating bucket polynomials over many slots, and proving active security with abort when authentication keys are reused across numerous preprocessing blocks. \ScalePSI resolves both through three coordinated protocol and proof techniques.

\paragraph{Shared-Coefficient Bucket Polynomials}
Alice maps each query $x_i$ to one of two candidate buckets via bipartite cuckoo matching~\cite{cuckoo,hk} across $K$ buckets ($N$ padded slots), while Bob encodes each key $y\in Y$ as a root of $P_g(T)=\prod_{y\in Y_g}(1+T/y)$ ($\deg\le D$) in \emph{both} candidate buckets. Evaluating one bucket polynomial per slot yields $[v_i]=[P_{g_i}(z_i)]$, which vanishes if and only if $z_i\in Y$. Crucially, whereas naive secret evaluation transmits masked coefficients separately for every slot ($ND$ field words), Bob broadcasts bucket $g$'s $D$ masked coefficients $e_{gj}=P_{gj}+B_{gj}$ once for all queries assigned to bucket $g$, and Alice sends one masked query ratio $u_i=z_i/r_i$ per slot using preprocessed roots $r_i\in F^*$. With preprocessed mixed products $[r_i^j B_{g_i j}]$, local evaluation requires only $N+KD$ online field words—cutting coefficient traffic by $64.5\times$ (242.0 to 3.75~MB) and total online traffic by $17.0\times$ at $n=2^{16}$.

\paragraph{Compact Polynomial Consistency Checks and Private Return}
To prevent a malicious party from injecting invalid keys, omitting bucket copies, or tampering with match routing, \ScalePSI certifies input validity, cuckoo placement, bucket roots, and private Bene\v{s} routing~\cite{benes} directly through three algebraic identities over $F[T]$ and $F[a,\xi]$. Partitioning each product chain into 32-factor recurrences yields compact degree-34 VOLE-ZK~\cite{qs} checks totaling under 400~KB—a $609\times$ reduction relative to proving every evaluation multiplication individually. A five-layer full-field zero test then extracts secret match flags, and the preprocessed Bene\v{s} network restores Alice's original row order before transferring both $[f_i^*]$ and $[Z_i]$ into the SPDZ output domain.

\paragraph{Surviving Mass Under Selective Abort}
Our dealer-free preprocessing reuses authentication keys across hundreds of correlation-generation blocks, creating dependencies between successive verification steps: a passing check that reveals $e=b+k$ restricts the posterior law of $k$ to the passing set, rendering a fresh-uniform-key assumption unsound. We track the exact unconditioned \emph{surviving mass} over visible transcripts and hidden keys across all execution branches (Lemma~\ref{lem:weight}), lift it to auxiliary multiplications via a weighted-shift lemma (Lemma~\ref{lem:shift}) and to the entire mixed-product table via a joint projection lemma under three global locking barriers (Lemma~\ref{lem:project}), and smooth the deliverable output MAC key with dual-group Carter--Wegman hashing~\cite{hash} prior to the final refresh cut (Lemma~\ref{lem:cut}). This establishes straight-line simulation under DDH in the programmable random-oracle model (Theorem~\ref{thm:main}).

\subsection{Contributions and Related Work}\label{sec:related}

\paragraph{Contributions}
\begin{itemize}[leftmargin=*,nosep]
  \item \textbf{Cardinality-Hiding Circuit-PSI.} \ScalePSI is, to our knowledge, the first dedicated two-party maliciously secure Circuit-PSI protocol hiding $|X\cap Y|$ while outputting SPDZ-authenticated shares in Alice's input order with dealer-free preprocessing.
  \item \textbf{Surviving-Mass Proof and Mechanization.} We prove single-session static malicious security with abort under DDH in the PROM (concrete statistical error bound below $6.403\cdot 10^{-13}$), with the core algebraic, surviving-mass, and compositional theorems mechanized in Lean~4.
  \item \textbf{Implementation and Evaluation.} At $n=2^{16}$, \ScalePSI sends 14.87~MB online ($58.3\%$ less than McPSI~\cite{yang} (PETS'25), $88.5\%$ less than SH-DOPRF~\cite{sh} (ACM~CCS'26)), runs $2.22\times$--$2.87\times$ faster online than McPSI across LAN and WAN (1.09~s LAN, faster than semi-honest VOLE-PSI~\cite{rs} (EUROCRYPT'21) at 1.37~s), and finishes preprocessing $6.0\times$--$7.9\times$ faster across $n\in\{2^{10},2^{12},2^{14}\}$ (137.1~s and 2.81~GiB peak memory at $2^{16}$). We also accelerate online polynomial evaluation by $20.6\times$ using characteristic-2 additive FFTs and transposed multipoint evaluation~\cite{cantor,gaomateer,bls}. Source code, benchmarks, and Lean~4 proofs are available at \url{https://github.com/litchi-leeDUT/ScalePSI}.
\end{itemize}

\paragraph{Related Work}
Polynomial root encoding for private matching dates to Naor--Pinkas~\cite{np} and Freedman et~al.~\cite{fnp}. Semi-honest Circuit-PSI achieved linear complexity via batched programmable OPRFs~\cite{psty,cgs} and oblivious key--value stores (PaXoS~\cite{pax}, OKVS~\cite{okvs}, VOLE-PSI~\cite{rs}, subfield-VOLE~\cite{rr}, and lightweight OKVS PSI~\cite{ling}), yielding unauthenticated shares. In the malicious setting, Miao et~al.~\cite{mpr} construct PSI-Sum-with-Cardinality (explicitly revealing $|X\cap Y|$), while van~Baarsen and Stevens~\cite{vbs} amortize setup across sessions with unauthenticated receiver outputs. Closest to our work are McPSI~\cite{yang} (PETS'25) and SH-DOPRF~\cite{sh} (ACM~CCS'26), both of which leak $|X\cap Y|$ through plaintext comparison of shuffled OPRF outputs. Generic malicious 2PC such as SPDZ~\cite{spdz} and MASCOT~\cite{mascot,mpspdz} (CCS'16/20) can hide the count via oblivious sorting at orders-of-magnitude higher communication and round complexity.

%% file: sections/sec2_model.tex
\section{Model, Functionality, and Main Result}\label{sec:model}

Let $F=\F_{2^{128}}$ with $q=|F|=2^{128}$, represented in the polynomial basis modulo $X^{128}+X^7+X^2+X+1$ (field addition is bitwise XOR). Each party holds a set of $n=65{,}536$ distinct keys, $X=(x_i)_{i<n}$ for Alice ($\A$) and $Y=(y_i)_{i<n}$ for Bob ($\B$), drawn from the low 127 bits of $F$ excluding the reserved elements $0$ and $1$. Excluding $0$ and $1$ ensures that~\eqref{eq:ideal} unambiguously distinguishes matched keys from non-matches and that padding slots carrying $1$ never collide with real database keys. Integer labels embed into $F$ via their standard binary representation. We denote index ranges by $[n]=\{0,\ldots,n-1\}$, nonzero elements by $F^*=F\setminus\{0\}$, and authenticated sharings by $[v]$.

\paragraph{Ideal Functionality $\I$}
The functionality samples independent SPDZ output MAC key shares $\omega_\A,\omega_\B\in F$, sets $W=\omega_\A+\omega_\B$, and delivers each share privately to its owner. The corrupted interface accepts a single delayed input submission controlled by the simulator. For valid inputs $X,Y$, $\I$ defines the row-aligned binary match indicators $f^*=(f_i^*)_{i<n}$, the matched-key vector $Z=(Z_i)_{i<n}$, and the joint authenticated output tuple
\begin{equation}\label{eq:ideal}
  f_i^* = \ind\{x_i\in Y\},\quad Z_i = x_i f_i^*,\quad
  T = \big(f^*,\, Z,\, W f^*,\, W Z\big),
\end{equation}
lying in $\mathcal{T} = \{0,1\}^n \times F^n \times F^n \times F^n$ (where bits of $f^*$ embed as $0,1\in F$ in $Wf^*$). $\I$ supplies a uniform joint mask $U=(U_f, U_Z)\xleftarrow{\$}\mathcal{T}$ to the corrupted interface, which may subsequently instruct the functionality either to deliver or to abort. Upon delivery, the honest party receives its key share and $T+U$ (XOR on binary values and field entries); upon invalid input or abort, it receives $\bot$. Because both $[f^*]$ and $[Z]$ are refreshed jointly under $W=\omega_\A+\omega_\B$ in Stage~8 (Section~\ref{sec:return}), downstream circuits directly consume $[Z_i]$ as uniform field SPDZ shares and $[f_i^*]$ as authenticated Boolean shares over $\F_{2^{128}}$ (binary value shares $f_{\A,i},f_{\B,i}\in\{0,1\}$ with full-field MAC tags under $W$). Throughout, $\I$ keeps the intersection cardinality $|X\cap Y|$, match positions, bucket occupancies, and routing permutation completely hidden.

\paragraph{Adversarial Model}
We analyze a single protocol session over a private, authenticated, ordered channel in the presence of a static malicious adversary corrupting one party $C\in\{\A,\B\}$ with abort. Honest inputs and auxiliary information may be arbitrarily correlated and are fixed prior to the session; neither party accesses its input until both preprocessing confirmations succeed. Our proof holds in the classical programmable random-oracle model (PROM)~\cite{rom} with explicit domain separation across protocol version, session identifier, slot, purpose, role, coordinates, and output length. External random-oracle queries (including pre- and post-execution queries) are bounded by $Q=2^{40}$. The computational assumption is the standard DDH problem in the prime-order NIST P-256 group, where $\DDH(\mathcal{B})$ denotes the advantage of distinguishing $(P^a,P^b,P^{ab})$ from $(P^a,P^b,P^c)$ for independent nonzero exponents.

\begin{theorem}\label{thm:main}
For the parameter configuration over $\F_{2^{128}}$ in Table~\ref{tab:params} and every static malicious adversary in the above model, there exists a straight-line simulator for $\I$ such that every observer making at most $Q=2^{40}$ random-oracle queries has distinguishing advantage at most
\[
  \DDH(\mathcal{B})+\delta_{\rm reg}+2\eps_C+\delta_{\rm end}
  < \DDH(\mathcal{B}) + 6.403\cdot 10^{-13},
\]
where $C$ is the corrupted role and $\mathcal{B}$ runs the adversary, observer, and oracle simulation. All correlations are generated by the two parties themselves from P-256 base OTs.
\end{theorem}

The statistical error bound is governed by Bob's bucket-overflow tail $\delta_{\rm load}$, yielding load-failure security (and overall statistical security) $\lambda_s=40.5$ bits at $D=229$. As shown in Section~\ref{sec:ablations}, increasing $D$ to $273$ raises load-failure security to $83.9$ bits at a $4.8\%$ increase in online communication, at which point overall statistical security reaches approximately $59.1$ bits, limited by the non-load cryptographic error floor ($2\cdot 7.986\cdot 10^{-19}$).

\paragraph{Sequential Composition with Downstream SPDZ}
Because $\I$ masks $(f^*,Z,Wf^*,WZ)$ with fresh uniform $U\xleftarrow{\$}\mathcal{T}$ and Lemma~\ref{lem:cut} guarantees joint independence of $\omega_H$ (hence $W=\omega_\A+\omega_\B$) from the pre-refresh view, any downstream single-session SPDZ circuit sharing $(\omega_\A,\omega_\B)$ with independent fresh triples composes sequentially with \ScalePSI (concurrent execution and cross-session key reuse lie outside our single-session theorem).

\paragraph{Authentication Domains}
\ScalePSI uses two complementary MAC representations. All internal preprocessing lines and online consistency checks use pairwise BDOZ-style authentication~\cite{bdoz}: a holder keeps $(a,m)$ while the verifier holds $K=m+ka$ under local key $k$. Binding a private value $v$ sends a single offset $d=a+v$, updating the verifier's column to $K+kd$; combining with the holder's local key $c$ produces additive value--tag shares $(v,m+cv)$ and $(0,K+kd)$ whose tags sum to $(c+k)v$. At output delivery, shares are copied and refreshed into a global SPDZ MAC key $\omega_\A+\omega_\B$~\cite{spdz} that is algebraically independent of all internal keys.

\begin{table}[t]
\centering\footnotesize
\caption{Canonical protocol parameters ($n=2^{16}$, computational security $\lambda_c=128$, statistical security $\lambda_s=40.5$).}\label{tab:params}
\begin{tabular*}{\linewidth}{@{\extracolsep{\fill}}llr@{}}
\toprule
Symbol & Parameter & Value\\
\midrule
$n$ & Input keys per party & 65,536\\
$K$ & Buckets (512 left / 512 right) & 1,024\\
$N$ & Padded Alice slots ($512\cdot 65 + 512\cdot 64$) & 66,048\\
$D$ & Maximum bucket polynomial degree & 229\\
$KD$ & Shared coefficient columns & 234,496\\
$ND$ & Scaled evaluation terms & 15,124,992\\
$(N+K)D$ & Retained main-table rows (one guard per column) & 15,359,488\\
$(N+2K)D$ & Raw main-table rows (including projection tail) & 15,593,984\\
$Q$ & External random-oracle query bound & $2^{40}$\\
\bottomrule
\end{tabular*}
\end{table}

%% file: sections/sec3_online.tex
\section{Online Polynomial Join and Private Return}\label{sec:join}

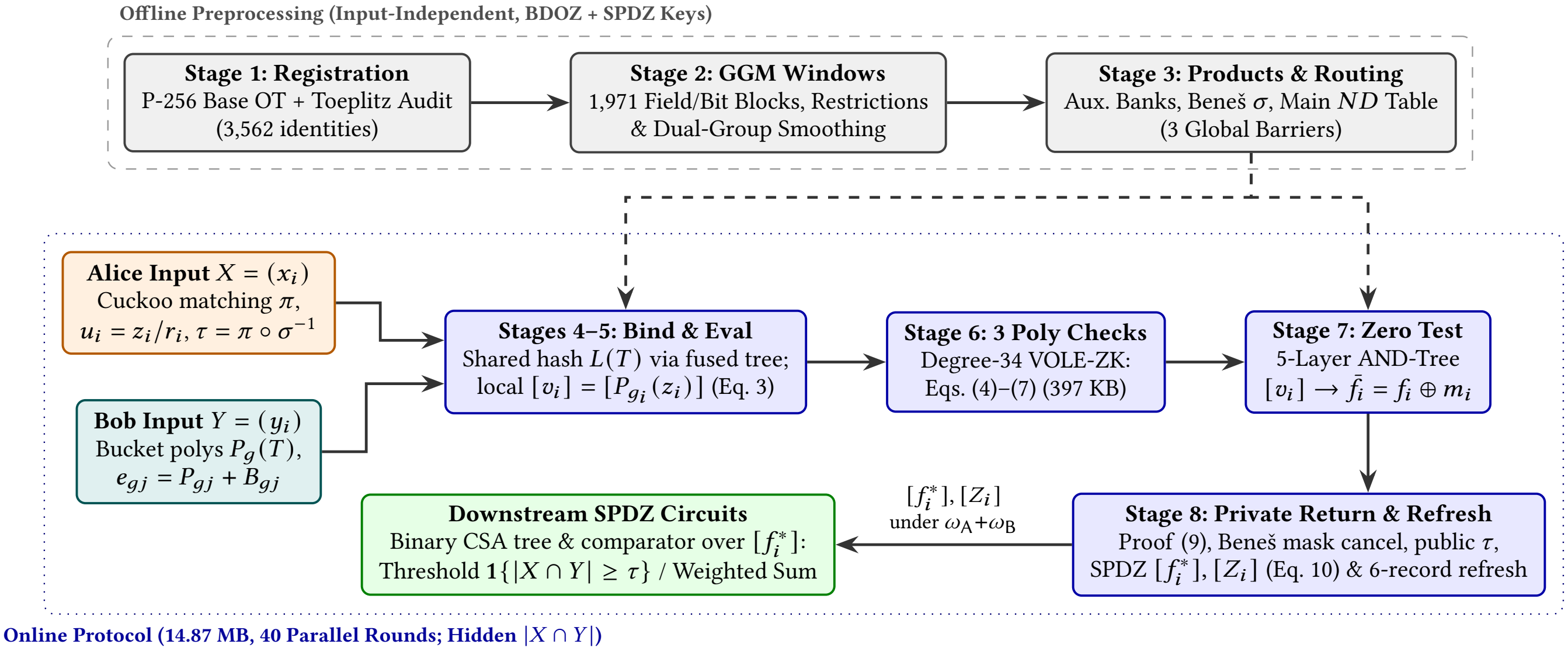
\begin{figure*}[t]
\centering
\resizebox{\textwidth}{!}{%
\begin{tikzpicture}[
  >=Stealth, font=\footnotesize,
  node distance=6mm and 7mm,
  box/.style={draw=black!75, rounded corners=2.5pt, align=center, minimum height=9.5mm, inner xsep=5pt, inner ysep=3pt, line width=0.65pt},
  off/.style={box, fill=gray!12},
  on/.style={box, fill=blue!9, draw=blue!65!black},
  privA/.style={box, fill=orange!12, draw=orange!70!black},
  privB/.style={box, fill=teal!12, draw=teal!65!black},
  ds/.style={box, fill=green!10, draw=green!50!black},
  arr/.style={->, line width=0.8pt, draw=black!80}
]
% Row 1: Offline Preprocessing
\node[off] (s1) {\textbf{Stage 1: Registration}\\P-256 Base OT + Toeplitz Audit\\(3,562 identities)};
\node[off, right=10mm of s1] (s2) {\textbf{Stage 2: GGM Windows}\\1,971 Field/Bit Blocks, Restrictions\\\& Dual-Group Smoothing};
\node[off, right=10mm of s2] (s3) {\textbf{Stage 3: Products \& Routing}\\Aux.\ Banks, Bene\v{s} $\sigma$, Main $ND$ Table\\(3 Global Barriers)};

% Row 2: Private Inputs (stacked cleanly on left) + Online Stages 4-7
\node[privA, below=10mm of s1, xshift=-10mm] (inA) {\textbf{Alice Input} $X=(x_i)$\\Cuckoo matching $\pi$,\\$u_i=z_i/r_i$, $\tau=\pi\circ\sigma^{-1}$};
\node[privB, below=4.5mm of inA] (inB) {\textbf{Bob Input} $Y=(y_i)$\\Bucket polys $P_g(T)$,\\$e_{gj}=P_{gj}+B_{gj}$};

\node[on, right=11mm of inA, yshift=-6mm] (s45) {\textbf{Stages 4--5: Bind \& Eval}\\Shared hash $L(T)$ via fused tree;\\local $[v_i]=[P_{g_i}(z_i)]$ (Eq.~\ref{eq:scaled})};
\node[on, right=8mm of s45] (s6) {\textbf{Stage 6: 3 Poly Checks}\\Degree-34 VOLE-ZK:\\Eqs.~\eqref{eq:hash}--\eqref{eq:roots} (397~KB)};
\node[on, right=8mm of s6] (s7) {\textbf{Stage 7: Zero Test}\\5-Layer AND-Tree\\$[v_i]\to\bar f_i=f_i\oplus m_i$};

% Row 3: Stage 8 directly below Stage 7, Downstream clearly to its left
\node[on, below=8mm of s7, xshift=-6mm] (s8) {\textbf{Stage 8: Private Return \& Refresh}\\Proof~\eqref{eq:return}, Bene\v{s} mask cancel, public $\tau$,\\SPDZ $[f_i^*],[Z_i]$ (Eq.~\ref{eq:out}) \& 6-record refresh};
\node[ds, left=24mm of s8] (ds) {\textbf{Downstream SPDZ Circuits}\\Binary CSA tree \& comparator over $[f_i^*]$:\\Threshold $\ind\{|X\cap Y|\ge\tau\}$ / Weighted Sum};

% Clean non-overlapping arrows
\draw[arr] (s1) -- (s2);
\draw[arr] (s2) -- (s3);
\draw[arr, dashed] (s3.south) -- ++(0,-4.5mm) -| (s45.north);
\draw[arr, dashed] (s3.south) -- ++(0,-4.5mm) -| (s7.north);
\draw[arr] (inA.east) -- ++(4.5mm,0) |- ([yshift=2.2mm]s45.west);
\draw[arr] (inB.east) -- ++(4.5mm,0) |- ([yshift=-2.2mm]s45.west);
\draw[arr] (s45) -- (s6);
\draw[arr] (s6) -- (s7);
\draw[arr] (s7.south) -- (s7.south |- s8.north);
\draw[arr] (s8.west) -- node[above, align=center, font=\scriptsize] {$[f_i^*],[Z_i]$\\under $\omega_\A{+}\omega_\B$} (ds.east);

% Background grouping boxes
\begin{scope}[on background layer]
  \node[fit=(s1)(s2)(s3), draw=black!40, dashed, rounded corners=3pt, inner sep=4.5pt, label={[font=\scriptsize\bfseries, text=black!70]above left:Offline Preprocessing (Input-Independent, BDOZ + SPDZ Keys)}] {};
  \node[fit=(inA)(inB)(s45)(s6)(s7)(s8), draw=blue!45!black, dotted, rounded corners=3pt, inner sep=5pt, label={[font=\scriptsize\bfseries, text=blue!60!black]below left:Online Protocol (14.87 MB, 40 Parallel Rounds; Hidden $|X\cap Y|$)}] {};
\end{scope}
\end{tikzpicture}}
\caption{End-to-end architecture of \ScalePSI. Solid arrows denote online data flow; dashed arrows supply authenticated preprocessed correlations; colors distinguish offline preprocessing (gray), Alice's private inputs (orange), Bob's private inputs (teal), online authenticated steps (blue), and downstream SPDZ circuits (green).}\label{fig:arch}
\Description{Architecture block diagram showing offline preprocessing stages 1 to 3 feeding online stages 4 to 8 and downstream SPDZ threshold and weighted-sum circuits.}
\end{figure*}

Fig.~\ref{fig:arch} provides an end-to-end architectural overview of \ScalePSI across all eight stages and downstream SPDZ computation. We first present the online protocol (Stages~4--8), assuming four classes of authenticated correlations prepared during preprocessing: (1) restricted input and hash masks together with private Bene\v{s} switch controls and inverse switch labels for placement; (2) Alice's secret nonzero roots $r_i\in F^*$, their authenticated powers $[r_i^j]$, Bob's bucket coefficient masks $[B_{gj}]$, and the $ND$ mixed products $[r_i^j B_{g_i j}]$ for polynomial evaluation; (3) per-party bit masks and $251N$ precomputed gate products for the five-layer zero test; and (4) routed return masks along with SPDZ-domain copies and products for output delivery. Section~\ref{sec:offline} constructs all four classes directly between the two parties.

\subsection{Input Binding, Cuckoo Placement, and Scaled Evaluation}

\paragraph{Input Binding and Shared Hash}
Each party binds its $n$ keys using low-127-bit restricted masks. Both parties then commit to and open independent seeds defining a shared random polynomial $L\in F[T]$ of degree below $n$. Set $G(T)=T(T+1)$, $H(T)=1+G(T)L(T)$, and $h(x)=H(x)/G(x)$ on real keys. The low nine bits $\ell(x)=L_9(h(x))$ select a left bucket in $[0,511]$ and the next nine bits $s(x)=512+J_9(h(x))$ select a right bucket in $[512,1023]$. Using a direct-sum mask $r=r_{\rm ker}+\sum_{b<18}2^b r_b$, where $r_{\rm ker}$ has 18 low zero bits and $(r_b)_{b<18}$ are fresh bit lines, publishing a single offset $d=h(x)+r$ simultaneously binds $[h(x)]$, $[\ell(x)]$, and $[s(x)]$ via the linear projections $d$, $L_9(d)$, and $512+J_9(d)$.

\paragraph{Placement and Shared-Coefficient Evaluation}
Alice computes a maximum bipartite matching~\cite{cuckoo} assigning each $x_i$ to one slot in bucket $\ell(x_i)$ or $s(x_i)$ across $N=66{,}048$ slots ($512$ buckets of 65 slots and $512$ of 64), filling unused slots with $1$. Write $\pi:[N]\to[N]$ for the bijection from slots to padded input indices, $z_i=x'_{\pi(i)}$, and $g_i$ for the bucket of slot $i$. Bob inserts each $y\in Y$ into \emph{both} candidate buckets and forms
\[
  P_g(T)=\prod_{y\in Y_g}(1+T/y)=1+\sum_{j=1}^{D} P_{gj}T^j,\qquad D=229,
\]
aborting if placement is infeasible or any bucket exceeds degree $D$.

Alice publishes one masked query ratio $u_i=z_i/r_i$ per slot ($N$ field elements), and Bob publishes one masked coefficient $e_{gj}=P_{gj}+B_{gj}$ per bucket and degree ($KD$ field elements). Both parties then compute locally:
\begin{equation}\label{eq:scaled}
  [v_i] = [1] + \sum_{j=1}^{D} u_i^j\big([p_{ij}B_{g_i j}] + e_{g_i j}[p_{ij}]\big) = [P_{g_i}(z_i)],
\end{equation}
where $p_{ij}=r_i^j$. Since $u_i^j r_i^j(B_{g_i j}+e_{g_i j})=z_i^j P_{g_i j}$,~\eqref{eq:scaled} yields an authenticated share of $P_{g_i}(z_i)$ while keeping every power $p_{ij}$ and mixed product secret. Crucially, multiplying $[p_{i1}]=[r_i]$ by the public ratio $u_i$ yields the exact authenticated query share $[z_i]=u_i[p_{i1}]$ checked directly in~\eqref{eq:hash}--\eqref{eq:perm} (with low-127-bit input range enforced by the restricted masks). Every slot in bucket $g$ shares the same $D$ coefficient offsets $e_{gj}$, compressing online coefficient traffic from $ND$ (242.0~MB) to $KD$ (3.75~MB).

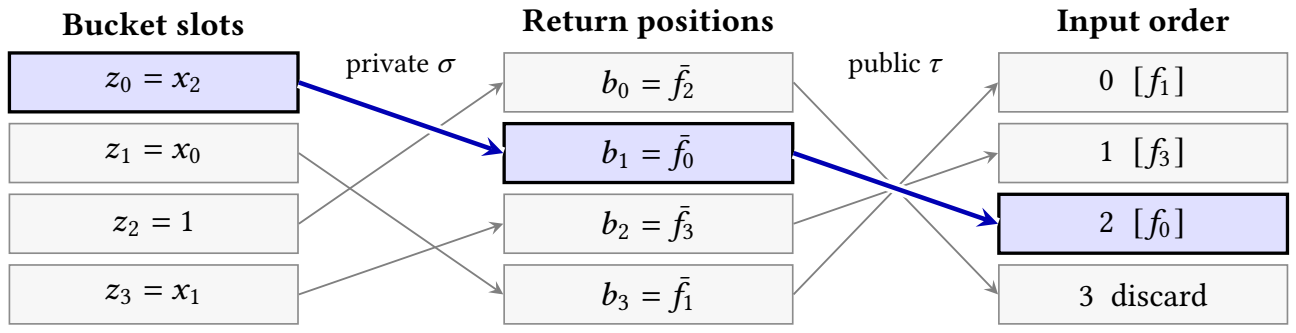
\begin{figure}[t]
\centering
\resizebox{\linewidth}{!}{%
\begin{tikzpicture}[x=1cm,y=1cm,>=stealth,font=\small,
 cell/.style={minimum width=2.45cm,minimum height=5.0mm,draw=black!45,fill=black!3,inner sep=0pt},
 active/.style={draw=black,fill=blue!12,line width=.8pt},
 link/.style={->,draw=black!50,line width=.45pt},
 track/.style={->,draw=blue!70!black,line width=1.1pt,preaction={draw=white,line width=2.8pt,-}}]
\foreach \x/\t in {0/{Bucket slots},4.2/{Return positions},8.4/{Input order}}{
 \node[font=\small\bfseries] at (\x,.50) {\t};}
\node[font=\footnotesize] at (2.1,.14) {private $\sigma$};
\node[font=\footnotesize] at (6.3,.14) {public $\tau$};
\foreach \i/\key/\flag/\out in {0/{x_2}/{\bar f_2}/{[f_1]},1/{x_0}/{\bar f_0}/{[f_3]},2/{1}/{\bar f_3}/{[f_0]},3/{x_1}/{\bar f_1}/{\mathrm{discard}}}{
 \node[cell] (s\i) at (0,-.60*\i) {$z_{\i}=\key$};
 \node[cell] (r\i) at (4.2,-.60*\i) {$b_{\i}=\flag$};
 \node[cell] (o\i) at (8.4,-.60*\i) {$\i\ \ \out$};}
\node[cell,active] at (s0) {$z_0=x_2$};
\node[cell,active] at (r1) {$b_1=\bar f_0$};
\node[cell,active] at (o2) {$2\ \ [f_0]$};
\foreach \i/\j in {1/3,2/0,3/2}{\draw[link] (s\i.east) -- (r\j.west);}
\foreach \i/\j in {0/3,2/1,3/0}{\draw[link] (r\i.east) -- (o\j.west);}
\draw[track] (s0.east) -- (r1.west);
\draw[track] (r1.east) -- (o2.west);
\end{tikzpicture}}
\caption{Private return for three keys and one padding slot. Slot $0$ carries $x_2$; its masked flag moves via secret $\sigma$ to position $1$, where the routed mask cancels on shares, and public $\tau=\pi\circ\sigma^{-1}$ restores row $2$ while keeping $\pi$ hidden.}\label{fig:route}
\Description{Diagram illustrating private return routing from four bucket slots through a private permutation sigma to return positions and then via public permutation tau back to Alice's original input order.}
\end{figure}

\subsection{Polynomial Input Certification}

For a bound list $z$ of length $m$ ($N$ for Alice and $n$ for Bob), define $A(T)=\prod_i(T+z_i)$, $A_i(T)=\prod_{j\ne i}(T+z_j)$, and $C(T)=(T+1)^{m-n}$. The prover binds Lagrange weights $w_i$ ($w_i=1/A'_{\rm real}(z_i)$ on real keys and $0$ on padding), hash values $h_i$, and the endpoints $Q_z(0),Q_z(1)$ of a linear quotient $Q_z$. Putting $U=\sum_i w_i A_i$ and $V=\sum_i w_i h_i A_i$, the verifier checks
\begin{equation}\label{eq:hash}
  U = C,\qquad G V + H C = Q_z A.
\end{equation}
Preprocessing binds Alice's uniform secret permutation $\sigma$ of $[N]$. Alice publishes $\tau=\pi\circ\sigma^{-1}$ (Fig.~\ref{fig:route}). Using the bound bucket segments $\ell_i,s_i$, the verifier tests three polynomial identities over $F[a,\xi]$:
\begin{align}
  (z_i+1)(\ell_i+g_i)(s_i+g_i) &= 0, \label{eq:place}\\
  \prod_{i<N}(a+\xi\sigma(i)+z_i) &= \prod_{j<N}(a+\xi j+x'_{\tau(j)}), \label{eq:perm}\\
  \prod_{g<K} P_g(a+\xi g) &= Q_Y(0)^2 \prod_{j<n}(y_j+a+\xi\ell_j)(y_j+a+\xi s_j). \label{eq:roots}
\end{align}

\begin{lemma}\label{lem:bind}
If~\eqref{eq:hash}--\eqref{eq:roots} hold as formal identities, then all real keys are valid and distinct, Bob inserted both copies of every key with its prescribed bucket labels, and $v_i=0$ in~\eqref{eq:scaled} if and only if slot $i$ holds a matching real key.
\end{lemma}
\begin{proof}
Comparing monic linear factors in $a$ in~\eqref{eq:perm} enforces $z_i=x'_{\tau(\sigma(i))}$ and rules out indices $\ge N$. In~\eqref{eq:hash}, a repeated root distinct from $1$ annihilates $U$ while leaving $C$ nonzero; evaluating $GV+HC=Q_z A$ at $T=0$ excludes zero roots; and if $1$ had multiplicity $b>m-n$, both $GV$ and $Q_z A$ would carry $(T+1)^b$ while $HC$ has exact multiplicity $m-n$. Hence padding is exact, $U(z_i)=C(z_i)\ne 0$ at every real key, and $h_i=H(z_i)/G(z_i)$, so~\eqref{eq:place} enforces legal bucket placement. For Bob, $Q_Y(0)=1/\prod_j y_j$; substituting $a=y+\xi g$ in~\eqref{eq:roots} forces $P_g(y)=0$ for every required pair, while degree equality and constant term $1$ rule out extraneous roots. Because $1\notin Y$, \eqref{eq:scaled} vanishes if and only if $z_i\in Y$.
\end{proof}

\subsection{Degree-34 Private Checks and Shared Openings}\label{sec:checks}

Each check enforces a strict four-step order: (1) all primary witnesses (keys, hashes, weights, bucket labels, permutation positions, and bucket coefficients) are locked via BDOZ offsets prior to any challenge; (2) the verifier draws random $t\in F$ (high bit 1) for~\eqref{eq:hash} and independent $(a,\xi)\in F^2$ for~\eqref{eq:perm}--\eqref{eq:roots}; (3) the prover binds intermediate 32-factor endpoints $(A,U,V)\leftarrow(A(t+z), U(t+z)+Aw, V(t+z)+Awh)$ (and analogously for the product chains), whose recurrence checks prevent post-point witnesses from altering the fixed underlying polynomial identity; and (4) an independent folding challenge $\rho$ combines all $M$ degree-34 constraints into one VOLE-ZK check. Soundness thus decomposes into the Schwartz--Zippel error ($\le 2d'/q$~\cite{schw}) plus the folding error ($\le (M-1)/q$).

\paragraph{Private Degree-$d$ Response}
Following VOLE-ZK~\cite{wolv,qs}, each bound value $v$ is represented as $m+Sv$ and each public constant $b$ as $Sb$, homogenized to degree $d$ ($d=2$ for local quadratic checks and $d=34$ for 32-factor online recurrences). Folding $M$ constraints by Horner evaluation at fresh $\rho$ and adding $\sum_{j=0}^{d-2} S^j(m_j+Su_j)$ from fresh masks produces a polynomial $P(S)$. The prover sends $P$'s evaluations at the binary embeddings of $0,\ldots,d-1$; the verifier interpolates $R$ ($\deg R<d$) and verifies $R(k)=P(k)$ from its verification columns. A nonzero residual cancels with probability at most $(M-1)/q$, and any nonzero $P-R$ specifies at most $d$ candidate keys. Against a corrupt verifier holding key $c$, the fresh masks contribute a uniform term $(S+c)W(S)$ ($\deg W\le d-2$), enabling exact simulation from $P(c)$.

\paragraph{Authenticated Shared Opening}
To open a shared vector, both parties commit with independent 256-bit salts, reveal only the salts, and verify the peer's commitment against their own residual vector. For intended total $v$, declared value $z$, keys $c,k$, and tags $\ell_C,\ell_H$,
\begin{equation}\label{eq:open}
  \ell_H + kz = \ell_C + cz + (c+k)(v+z).
\end{equation}
Any erroneous coordinate produces $v+z\ne 0$, uniquely fixing one candidate key $k$.

\subsection{Five-Layer Zero Test and Private Return}\label{sec:return}

To obtain secret match flags $f_i=\ind\{v_i=0\}$ while keeping every $v_i$ hidden, the parties open $v_i$ masked by 128 fresh shared bits, complement the public bits, and evaluate a five-layer AND-tree of widths $128\to 43\to 15\to 5\to 2\to 1$ comprising 42, 14, 5, 1, and 0 ternary gates and 1, 0, 0, 1, and 1 binary gates per slot. Each gate with input indices $J$, public masked bits $d_j$, masks $m_j$, and fresh output mask $m'$ opens $m'+\prod_{j\in J}(m_j+d_j)$ from precomputed subset products (65 output masks and $65+3(42+14+5+1)=251$ bit products per slot, i.e., $518{,}064$ packed 32-bit products), authenticating every layer before advancing. The final layer outputs public masked flags $\bar f_i = f_i + m_i$.

Alice binds private bits $b_j$ before fresh $a,\xi$ and proves the return identity
\begin{equation}\label{eq:return}
  \prod_{i<N}(a+\xi\sigma(i)+\bar f_i) = \prod_{j<N}(a+\xi j+b_j),
\end{equation}
enforcing $b_{\sigma(i)}=\bar f_i$. Preprocessed forward Bene\v{s} routing places $m_i$ at $\sigma(i)$; cancelling it on shares and applying public $\tau$ restores Alice's original row order and discards padded positions. For each row $i<n$, the parties open $c_i=f_i^*+b_i^*$ with a fresh bit $b_i^*$ copied into the SPDZ output domain, obtaining both the SPDZ-authenticated binary match indicator $[f_i^*]$ and the matched-key share $[Z_i]$ under $\omega_\A+\omega_\B$ from input mask $q_i$ ($d_i=x_i+q_i$):
\begin{equation}\label{eq:out}
  [f_i^*] = [b_i^*] + [c_i],\qquad
  [Z_i] = [q_i b_i^*] + d_i[b_i^*] + c_i([q_i] + [d_i]) = [x_i f_i^*].
\end{equation}
Thus $v_i$ denotes the internal bucket evaluation, $f_i=\ind\{v_i=0\}$ the slot-level match bit, $f_i^*$ the row-aligned SPDZ match indicator, and $Z_i=x_i f_i^*$ the matched-key output in~\eqref{eq:ideal}. A strictly ordered six-record refresh (commitments, openings, and confirmations from Alice and Bob) derives a common joint refresh mask $M=(M_f,M_Z)\in\mathcal{T}=\{0,1\}^n\times F^n\times F^n\times F^n$ locally from the opened seed pair via domain-separated RO expansion, and adds $M_f$ to $[f^*]$ and $M_Z$ to $[Z]$ on both sides. Expanding both masks from the same seed adds zero wire bytes and zero rounds while ensuring that honest release of the joint output $T$ occurs if and only if both confirmations succeed.

%% file: sections/sec4_offline.tex
\section{Dealer-Free Preprocessing Under Reused Keys}\label{sec:offline}

Both parties generate every correlation directly in three preprocessing stages (Stages~1--3). Because selective aborts can bias reused authentication keys (Table~\ref{tab:windows}), the construction and security proof maintain the joint distribution over transcripts and hidden keys at every boundary. Complete proofs of Lemmas~\ref{lem:audit}--\ref{lem:project} appear in Appendices~\ref{app:reg}--\ref{app:prod}.

\begin{table}[t]
\centering\footnotesize
\caption{Authentication keys shared across preprocessing blocks and windows. Dual-group smoothing protects the deliverable output keys.}\label{tab:windows}
\begin{tabular*}{\linewidth}{@{\extracolsep{\fill}}llrrrr@{}}
\toprule
Shared Key & Holder & Blocks & Windows & First & Last\\
\midrule
Internal key of Bob & Alice & 217 & 217 & 0 & 311\\
Internal key of Alice & Bob & 141 & 141 & 118 & 374\\
Internal $\beta$ & Alice & 9 & 9 & 209 & 217\\
Internal $\alpha$ & Bob & 5 & 5 & 236 & 240\\
Output key of Bob ($\omega_\B$) & Alice & 9 & 3 & 240 & 901\\
Output key of Alice ($\omega_\A$) & Bob & 5 & 3 & 242 & 901\\
\bottomrule
\end{tabular*}
\end{table}

\subsection{Stage 1: Registered Correlations}\label{sec:issue}

Stage~1 realizes an intermediate correlated-OT experiment $\mathcal{J}$ supplying 3,562 registered identities (538,408 positions) where the sender holds $(\Delta, V=W+\Delta U)$ and the receiver holds $(U,W)$. Building on matrix OT extension~\cite{iknp,kos} seeded by PVW DDH base OTs~\cite{pvw} in P-256, each identity uses $L_0=208$ rows of $m+80$ bits. Six bottom batches supply 740,896 seed positions feeding two upper queues (only four identities span a batch boundary).

Once the 208 rows are fixed, the sender samples a random binary Toeplitz audit matrix $G=[A\mid I_{80}]$, verifies $Gq_i=d_i+x_i g$ for all $i<208$, and upon success releases an independent $128\times 208$ Toeplitz compression matrix $D_0$ to output $(D_0 x, D_0 q)$ while discarding the 80-bit tail. A final commit-and-open public translation $(\Delta',U',V',W')=(\Delta+f, U+a, V+b+\Delta a, W+b+fU')$ aligns the corrupt party's output identity with its ideal key.

\begin{lemma}[Adaptive Audit]\label{lem:audit}
Against a corrupt receiver, the passing probability mass on which compressed rows fail to admit a common difference with a uniform hidden sender word is at most $4\cdot 2^{-80}$ per audit (at most $4\cdot 3568\cdot 2^{-80}$ across all 3,568 audits).
\end{lemma}

\subsection{Stage 2: Punctured GGM Windows and Surviving Mass}\label{sec:windows}

The 3,562 registered identities feed 1,971 blocks across 1,048 windows. Each block combines a punctured GGM tree~\cite{ferret} (revealing all leaves except one secret hole to the receiver) with a 128-bit registered anchor under verifier key $k_i$:
\begin{itemize}[leftmargin=*,nosep]
  \item \textbf{Field blocks:} $31g$ depth-8 trees ($g\in\{1,2\}$ groups) over $\F_{256}$ embedded in $F$ via an order-255 element $\theta$. Sixteen systematic hole bytes form a uniform word $b_j\in F$; 15 parity bytes are aligned via tagged differences (120 bit tags) and verified by a 64-row random $\F_{256}$-linear fold with dedicated tails.
  \item \textbf{Bit blocks:} $13g$ trees of depths $(10^{11},9^2)$ specifying 128 bits, verified via 128 trial bits and 192 binary fold rows. As confirmed in Section~\ref{sec:ablations}, 13 trees sit at a favorable communication--computation trade-off, reducing wire traffic by $90.5\%$ relative to dense bit OT.
\end{itemize}
After the fold succeeds, the verifier sends $e=k_i+b_1$ (for $g=1$) or $(u,e=k_i+b_1+ub_2)$ (for $g=2$), shifting the block into $m^*+k_i a^*$, followed by a sacrificial trial check against the anchor and a window-boundary public translation. Subspace constraints (127-bit inputs, 110-bit hash kernels, and 96-bit packed-product kernels) are enforced by publishing $s=D_r a'$ under restriction map $D_r$ and checking 128 binary folds. Upon receiving the corrupt party's online input offset $l$, the simulator records the extracted input once as
\begin{equation}\label{eq:extract}
  x_C^* = a^* + d + J_r s + l.
\end{equation}

\paragraph{Tracking Selective-Abort Bias}
Passing a check on $b\in S$ and revealing $e=b+k_i$ concentrates the conditional law of $k_i$ onto $e+S$, affecting every later window that reuses $k_i$. Lemma~\ref{lem:weight} preserves this dependence explicitly through unconditioned product weights across all execution leaves:

\begin{lemma}[Surviving Mass and Dual-Group Smoothing]\label{lem:weight}
In the protected experiment, for every bounded continuation $\Phi$ at any window boundary, the joint expectation has the exact form
\begin{equation}\label{eq:mass}
  \sum_h \mu(h)\,\E_{k,X}\!\left[\prod_i p_i^h(k_i)\,\Phi(h,k,X)\right],
\end{equation}
where $h$ is the full visible transcript, $k$ has independent uniform priors per honest key, $X$ holds independent unused body coordinates, and $0\le p_i^h\le 1$. A dual-group block ($g=2$) replaces its new factor on $k_i$ by a constant via Carter--Wegman universal hashing~\cite{hash} at statistical cost at most $1/(2\sqrt{q})=2^{-65}$.
\end{lemma}

Every block under a deliverable honest output key share ($\omega_\A$ or $\omega_\B$, denoted $\omega_H$) uses $g=2$ (9 blocks for corrupt Alice and 5 for corrupt Bob), placing the unnormalized surviving mass within the stated subprobability distance of a reference measure whose weight factors over a uniform independent share $\omega_H$ (equivalently, global SPDZ MAC key $W=\omega_H+\omega_C$)—avoiding any $1/s$ blowup from conditioning on low-probability survival events. Internal keys keep $p_i^h\le 1$, so any list of $r$ key candidates still costs at most $r/q$ under the prior. Crucially, the product factorization $\prod_i p_i^h(k_i)$ holds as a global structural invariant across all 1,048 windows because (i) every Stage~2 block and trial checks strictly a single anchor key $k_i$ against fresh, disjoint tree holes, (ii) window-boundary translations reindex each key $k_i\mapsto k_i+f_i$ independently, and (iii) Stages~3--8 consume each key's weight on disjoint coordinates via Lemmas~\ref{lem:shift}--\ref{lem:project} prior to any cross-key combination (Appendix~\ref{app:reg}).

\subsection{Stage 3: Auxiliary Products, Routing, and Main Table}\label{sec:prod}

\paragraph{Auxiliary Banks and Bene\v{s} Routing}
Two auxiliary multiplication banks ($1{,}103{,}712$ internal columns and $65{,}536$ output columns, totaling $289.97\text{M}$ 16-bit transfers) construct authenticated Beaver cross products~\cite{beaver} via 31-point $\F_{256}$ interpolation and two-direction blinding under keys $(\alpha,\beta)$. A weighted-shift lemma decouples the surviving operand from the biased key:

\begin{lemma}[Weighted Shift]\label{lem:shift}
For independent uniform $b,U$, independent $k$ with $0\le w(k)\le 1$, and $G$ fixed before $U$, replacing $x=b+Uk$ on $G(b)=d(U)$ by a fresh uniform vector changes any $[0,1]$ score of $(U,x)$ by at most $1/(2\sqrt{q})$.
\end{lemma}

Bit multiplications for the five-layer zero test ($518{,}064$ packed products) and the 33-stage Bene\v{s} network~\cite{benes} ($2n$ wires, $67{,}584$ packed products) pack 32 bit products into one field product via $\F_{16}$ embedding, decoded using 32 bit lifts and 96 kernel lines. To guarantee exact uniformity of $\sigma\in S_N$ (since uniform Bene\v{s} switch bits do not induce a uniform permutation), Alice first samples $\sigma\xleftarrow{\$} S_N$ uniformly via Fisher--Yates shuffling (fixing wires $[N,2n)$) and deterministically computes its 33-stage switch bits through recursive bipartite cycle 2-coloring. Reverse traversal on public labels binds $\sigma^{-1}$ under the exact same authenticated controls, and a fresh-constant random linear combination binds copied input and return masks across the internal and SPDZ output key domains.

\paragraph{Main $ND$ Table and Three Global Barriers}
The main table prepares all $ND=15{,}124{,}992$ mixed products $[r_i^j B_{g_i j}]$ across $KD=234{,}496$ columns of height $h_j\in\{65,66\}$ (one guard row per column) plus one scalar projection tail per column ($15{,}593{,}984$ raw rows). Define the joint projection $P_v(x,z)_j=x_j+v_j z_j$ over $\mathcal{R}=\prod_j(F^{h_j}\times F)\to\mathcal{X}=\prod_j F^{h_j}$ for independent $v_j\in F^{h_j}$.

To defeat adaptive cross-column attacks, the main table enforces three global synchronization barriers: (1) Bob binds all right scalars and his single key declaration $\widehat\kappa$ before projection begins; (2) Alice commits with fresh salts to all left guard offsets, power offsets $p+R$, and corrections $\delta=A+p$ before any right direction $U$ is sampled; and (3) Bob locks all right shares $T^0=T^p+UK_R$ before Alice opens any left commitment. Against corrupt Alice, Lemma~\ref{lem:shift} decouples the right table $B=b+U\widehat\kappa$ globally; against corrupt Bob, Lemma~\ref{lem:project} decouples the entire left table simultaneously:

\begin{lemma}[Joint Projection]\label{lem:project}
For uniform independent $a\in\mathcal{R}$, $v\in\mathcal{X}$, fixed binary affine $f:\mathcal{R}\to\mathcal{R}$, any $d(v)$, and any $0\le R\le 1$,
\begin{align*}
  \Big|\E_{v,a}\ind\{P_v f(a)=d(v)\}R(v,P_v a)&\\
  -\E_v\big(\Pr_a[P_v f(a)=d(v)]\,\E_{x}R(v,x)\big)\Big|
  &\le \frac{1}{2q} + q^{-65}.
\end{align*}
\end{lemma}
Thus Alice's roots $r_i\in F^*$ remain uniformly hidden for the online ratios $u_i=z_i/r_i$ even given all opened correction vectors and MAC checks.

%% file: sections/sec5_security.tex
\section{Security Proof and Formal Verification}\label{sec:security}

\subsection{Straight-Line Simulation and Proof of Theorem~\ref{thm:main}}\label{sec:sim}

\paragraph{Proof Roadmap}
The proof of Theorem~\ref{thm:main} composes our lemmas in execution order. First, Lemma~\ref{lem:audit} replaces Stage~1's P-256 base OTs and 3,568 Toeplitz audits with the ideal correlated-OT distribution $\mathcal{J}$ at cost $\DDH(\mathcal{B})+\delta_{\rm reg}$. Second, Lemma~\ref{lem:weight} tracks the exact surviving mass of reused authentication keys across all 1,048 Stage~2 windows and smooths every block under the honest output key share $\omega_H$ (yielding global SPDZ MAC key $W=\omega_H+\omega_C$) via dual-group universal hashing. Third, Lemmas~\ref{lem:shift} and~\ref{lem:project} decouple Stage~3's auxiliary multiplication banks and 234,496-column main table from biased keys, while Lemma~\ref{lem:bind} guarantees that passing the Stage~6 and Stage~8 polynomial checks enforces exact input and routing consistency. Together, these steps establish the before-refresh cut $\mathsf{Cut}_{\rm refresh}$ (Lemma~\ref{lem:cut}), which decouples the entire pre-refresh transcript from the honest input and yields straight-line simulation via the six-record output refresh.

The pre-refresh boundary $\mathsf{Cut}_{\rm refresh}$ lies immediately after the final internal MAC check and directly precedes the six-record output refresh. At $\mathsf{Cut}_{\rm refresh}$, a terminal path retains only its visible transcript and oracle answers, whereas a live path privately attaches the extracted corrupt input $x_C^*$ from~\eqref{eq:extract}, the corrupt reference pair $C_0$, and the honest output key share $\omega_H$ (given the corrupt party's known share $\omega_C$, $\omega_H\xleftarrow{\$}F \iff W=\omega_H+\omega_C\xleftarrow{\$}F$).

\begin{lemma}[Before-Refresh Cut]\label{lem:cut}
After registration, retain the visible transcript and oracle interface at every stop. On reaching refresh, attach privately $(x_C^*, C_0, \omega_H)$. For every bounded continuation scored in $[0,1]$, the real experiment is within unnormalized subprobability distance $\eps_C$ of a common reference experiment independent of the honest input $D$, whose live-branch surviving mass factors over a uniform independent honest key share $\omega_H\in F$ (equivalently, global key $W=\omega_H+\omega_C$).
\end{lemma}

\paragraph{Straight-Line Simulator}
Under Lindell's simulation framework~\cite{lind}, the simulator executes the adversary in a single pass:
\begin{enumerate}[leftmargin=*,nosep]
  \item \textbf{Registration.} Run Section~\ref{sec:issue} fixing the corrupt output identity to the ideal key share $\omega_C$ provided by $\I$ and sampling a virtual honest share $\omega_H^\circ\xleftarrow{\$}F$ (setting $W^\circ=\omega_H^\circ+\omega_C$).
  \item \textbf{Virtual honest execution.} Execute the honest protocol on fixed admissible input $D^\circ=(2,3,\ldots,65537)$, recording $x_C^*$ once via~\eqref{eq:extract} upon receiving the corrupt input offset. Any abort before refresh blocks honest delivery and skips querying $\I$.
  \item \textbf{Reference recovery.} Upon reaching refresh with valid $x_C^*$, evaluate $T^\circ=(f^{*\circ}, Z^\circ, W^\circ f^{*\circ}, W^\circ Z^\circ)$ from~\eqref{eq:ideal} in Alice's input order—namely $T(x_C^*, D^\circ; W^\circ)$ when $C=\A$ and $T(D^\circ, x_C^*; W^\circ)$ when $C=\B$—and compute the corrupt joint pre-refresh tuple $\widehat C_0 = T^\circ + H_0^\circ$ from the virtual honest pre-refresh tuple $H_0^\circ=(H_{0,f}^\circ, H_{0,Z}^\circ)$ (Lemma~\ref{lem:bind} excludes invalid inputs reaching this boundary outside the charged error).
  \item \textbf{Submission and six-record joint refresh.} Submit $x_C^*$ once to $\I$, obtain the uniform joint mask $U=(U_f,U_Z)\in\mathcal{T}$, and set the target refresh vector $M=(M_f,M_Z) = U + \widehat C_0$. In the six-record refresh (Alice commit, Bob commit, Alice open, Bob open, Alice confirm, Bob confirm), programming respects the fixed opening order: for \emph{corrupt Bob}, upon receiving Bob's commitment the simulator freezes any known preimage $\mathsf{seed}_\B$ straight-line from its RO query log—if present, it programs $M$ at $(\mathsf{seed}_\A,\mathsf{seed}_\B)$ before Alice opens; if absent, Alice still opens on schedule and any later valid opening by Bob is charged as a late preimage in $\delta_{\rm end}$. For \emph{corrupt Alice}, Bob waits for Alice's valid opening and programs $M$ before sending $\mathsf{seed}_\B$. The honest party delivers if and only if both final confirmations succeed; corrupt refusal to open or confirm aborts delivery identically in both worlds.
\end{enumerate}

\begin{proof}[Proof of Theorem~\ref{thm:main}]
Fix any observer making at most $Q=2^{40}$ queries. Switching registration to $\mathcal{J}$ costs $\DDH(\mathcal{B})+\delta_{\rm reg}$. At a fresh refresh address, exchanging uniform joint mask $M=(M_f,M_Z)\in\mathcal{T}$ for $U=M+C_0$ makes honest delivery equal $H_0+M=(H_0+C_0)+U=T+U$ jointly across $(f^*, Z, Wf^*, WZ)$. Protecting the refresh address across all domain-separated expansion blocks—charging early guesses of the 256-bit honest seed ($\le Q/2^{256}$), late preimages, digest collisions, and pre-existing RO pages (Appendix~\ref{app:budget})—costs at most $\delta_{\rm end}=64(Q+4)^2/2^{256}$. Applying Lemma~\ref{lem:cut} once forward for the actual honest input $D$ (cost $\eps_C$) and once in reverse for $D^\circ$ (cost $\eps_C$, replacing $\omega_H^\circ$ with the independent true honest share $\omega_H$, and hence $W^\circ$ with $W=\omega_H+\omega_C$, in the factored live-branch measure on unnormalized surviving mass) yields the simulator above with total distinguishing advantage $\DDH(\mathcal{B})+\delta_{\rm reg}+2\eps_C+\delta_{\rm end}$.
\end{proof}

\paragraph{Concrete Error Budget}
Appendix~\ref{app:budget} evaluates every loss term with exact rational arithmetic and outward rounding. By Hall's matching theorem~\cite{hall}, Alice's cuckoo placement failure is below $4.445\cdot 10^{-289}$. Bob's bucket overflow satisfies $1024\Pr[\mathrm{Bin}(n,1/512)\ge 230] < 3.201\cdot 10^{-13}$, dominating $\delta_{\rm load}$. All cryptographic and oracle terms—registration ($\delta_{\rm reg}$), all 1,971 windows ($\eps_{\rm win}\le 2.444\cdot 10^{-19}$), auxiliary and main-table shifts ($2^{-64}$ and $2^{-65}$), and refresh ($\delta_{\rm end}$)—sum to at most $7.986\cdot 10^{-19}$ (Alice corrupt) and $5.276\cdot 10^{-19}$ (Bob corrupt), six orders of magnitude below $\delta_{\rm load}$. Summing $\delta_{\rm reg}+2\eps_C+\delta_{\rm end}$ yields $<6.402008\cdot 10^{-13}<6.403\cdot 10^{-13}$.

\subsection{Lean~4 Mechanization and Executable Verification}\label{sec:verification}

To guard against algebraic and bookkeeping errors across the multi-window proof, we mechanized its core mathematical theorems in Lean~4.19~\cite{lean} with \texttt{mathlib}~\cite{mlib}, relying exclusively on Lean's standard axioms (\texttt{propext}, \texttt{Classical.choice}, and \texttt{Quot.sound}). The formalization covers single-audit replacement and adaptive continuation chaining (Lemma~\ref{lem:audit}), surviving-mass product-weight recursion and dual-group smoothing (Lemma~\ref{lem:weight}), mixed-height joint projection (Lemma~\ref{lem:project}), abstract frame-to-record reassembly, and the top-level compositional inequality combining registration replacement with surviving-mass recursion and final release equivalence on arbitrary $[0,1]$-valued continuations (Lemma~\ref{lem:cut} and Theorem~\ref{thm:main}). The P-256 DDH reduction, random-oracle bookkeeping, and protocol-to-affine reduction are completed as paper proofs in Appendices~\ref{app:reg}--\ref{app:budget}, while an accompanying executable verification harness exercises the full protocol dimensions and receiver state machine directly. Appendix~\ref{app:formal} details the exact Lean module breakdown and executable test coverage; both are released at \url{https://github.com/litchi-leeDUT/ScalePSI}.

%% file: sections/sec6_eval.tex
\section{Implementation and Evaluation}\label{sec:eval}

We implement the complete eight-stage \ScalePSI protocol and evaluate its end-to-end cost, its performance relative to state-of-the-art malicious and semi-honest Circuit-PSI protocols, the effect of each algebraic and algorithmic design choice, and its cardinality invariance and active-security enforcement.

\subsection{Implementation and Experimental Setup}\label{sec:setup}

\paragraph{Protocol Implementation}
Our C++20 implementation (available at \url{https://github.com/litchi-leeDUT/ScalePSI}) realizes all eight stages of \ScalePSI from P-256 base OTs through SPDZ output delivery. Field arithmetic over $\F_{2^{128}}$ uses hardware carry-less multiplication (PCLMULQDQ), Montgomery batch inversion~\cite{montgomery}, and parallel Karatsuba multiplication. Punctured GGM trees expand leaves via vectorized AES-NI with cache-tiled AVX2 accumulation, while Alice's cuckoo placement uses Hopcroft--Karp maximum bipartite matching~\cite{hk}. To accelerate online evaluation of the shared hash polynomial $L(T)$ and Lagrange weights $w_i=1/A'_{\rm real}(x_i)$, our implementation pairs a characteristic-2 Cantor/Gao--Mateer additive FFT~\cite{cantor,gaomateer} with Bostan--Lecerf--Schost transposed multipoint evaluation~\cite{bls} (sharing transforms across $L$ and $A'_{\rm real}$ with a single root Newton inversion), overlaps input-only tree construction with Stage~4 round trips, and uses in-place zero-test residue buffers over 40 dependency-preserving parallel rounds (with a 68-round serialized mode for ablation). We also implement two downstream SPDZ circuits operating on $[f_i^*]$: a threshold predicate $\ind\{|X\cap Y|\ge\tau\}$ opening one bit, and a row-aligned weighted sum over 8-bit payloads held by Alice.

\begin{table}[t]
\centering\footnotesize
\caption{Complete eight-stage dealer-free \ScalePSI cost breakdown at $n=2^{16}$ (8 threads per party, LAN). Runtimes come from one unified end-to-end execution (2.81~GiB Alice and 2.58~GiB Bob peak RSS; all tested outputs passed SPDZ MAC verification); communication reports exact standalone bidirectional protocol bytes.}\label{tab:cost}
\setlength{\tabcolsep}{3.0pt}
\begin{tabular*}{\linewidth}{@{\extracolsep{\fill}}lrrrr@{}}
\toprule
Stage & Alice (MB) & Bob (MB) & Total (MB) & LAN (s)\\
\midrule
1. Registration & 24.31 & 24.47 & 48.78 & 0.65\\
2. Windows \& Restrictions & 690.74 & 914.04 & 1,604.78 & 3.97\\
3. Products \& Routing & 2,533.13 & 382.53 & 2,915.66 & 132.43\\
\midrule
4. Input \& Hash Seed & 1.05 & 1.05 & 2.10 & 0.04\\
5. Route \& Witnesses & 3.31 & 5.85 & 9.16 & 0.91\\
6. Input Proofs & 0.17 & 0.17 & 0.33 & 0.55\\
7. Five-Layer Zero Test & 1.59 & 1.59 & 3.19 & 0.43\\
8. Return \& Delivery & 0.08 & 0.01 & 0.09 & 0.05\\
\midrule
Offline Subtotal & 3,248.17 & 1,321.05 & 4,569.22 & 137.05\\
Online Subtotal & 6.20 & 8.67 & \textbf{14.87} & \textbf{1.97}\\
Downstream Threshold & 0.02 & 0.02 & 0.05 & 0.119\\
\bottomrule
\end{tabular*}
\end{table}

\begin{table*}[t]
\centering\footnotesize
\caption{Comparison with existing Circuit-PSI protocols and generic malicious 2PC (8 threads per party; $n=2^{16}$ unless noted). Online latencies for VOLE-PSI, \ScalePSI, and McPSI report 10-trial medians (IQR in parentheses) across identical two-container TCP LAN, WAN-100M, and WAN-50M profiles.}\label{tab:sota_compare}
\setlength{\tabcolsep}{2.8pt}
\begin{tabular*}{\linewidth}{@{\extracolsep{\fill}}lcccccrrrr@{}}
\toprule
Protocol & Malicious & Auth. & Hides $|X\cap Y|$ & Order & Online (MB) & LAN (s) & WAN-100M (s) & WAN-50M (s) & Offline\\
\midrule
VOLE-PSI~\cite{rs} (EUROCRYPT'21) & \xmark & \xmark & \cmark & \xmark & 8.66 & 1.37 (0.12) & 2.85 (0.08) & 4.19 (0.22) & (total)\\
MP-SPDZ MASCOT~\cite{mascot} (CCS'16, $n{=}128$) & \cmark & \cmark & \cmark & \xmark & 21.47 & 0.63 (0.01) & 69.69 (0.09) & 134.53 (0.08) & 20.95~GB (77.7~s)\\
MP-SPDZ MASCOT~\cite{mascot} (CCS'16, $n{=}1024$) & \cmark & \cmark & \cmark & \xmark & --- & 1,889.0 (tot.) & --- & --- & 667.34~GB (tot.)\\
McPSI~\cite{yang} (PETS'25) & \cmark & \cmark & \xmark & \xmark & 35.65 & 3.14 (0.14) & 6.85 (0.18) & 11.65 (0.50) & 3.78~GB (OOM$^\dagger$)\\
SH-DOPRF~\cite{sh} (CCS'26)$^\ddagger$ & \cmark & \cmark & \xmark & \cmark & 129.00 & --- & --- & --- & 4.07~GB\\
\textbf{\ScalePSI (Ours)} & \cmark & \cmark & \cmark & \cmark & \textbf{14.87} & \textbf{1.09} (0.14) & \textbf{3.09} (0.17) & \textbf{5.18} (0.11) & 4.57~GB (137.1~s)\\
\bottomrule
\end{tabular*}
\vspace{1pt}
{\scriptsize MASCOT at $n=128$ reports isolated online medians over 5 LAN / 3 WAN-100M / 3 WAN-50M trials (3,143 rounds); $n=1024$ requires 667.34~GB and 1.13M rounds (infeasible over WAN). $^\dagger$McPSI's offline correlation cache exceeded our 9.7~GiB container memory limit at $n=2^{16}$; online timings measure the isolated online phase. $^\ddagger$Communication taken from~\cite[Table~1]{sh}; public source code is unavailable.}
\end{table*}

\paragraph{Cryptographic Instantiation}
We separate two security layers explicitly: Theorem~\ref{thm:main} proves security of the abstract protocol under DDH in the PROM, whereas our C++20 implementation instantiates base OTs with NIST P-256 PVW transfers, commitments and refresh expansion with domain-separated SHA-256, and GGM tree expansion with fixed-key AES-128 Davies--Meyer tweakable circular correlation-robust (TCCR) hashing ($H(x,t)=\mathsf{AES}_K(x\oplus t)\oplus x\oplus t$) using disjoint per-tree, per-window tweaks~\cite{ferret} under the fixed-key AES ideal-cipher assumption.

\paragraph{Experimental Environment}
All live benchmarks execute on an Intel Core i7-12700H processor (14 cores / 20 threads with AVX2, PCLMULQDQ, AES-NI, and SHA-NI) running Linux with 9.7~GiB of container memory. Alice and Bob execute in two isolated Ubuntu~24.04 containers communicating over a virtual Ethernet bridge with kernel-level bandwidth and round-trip latency shaping enforcing three standard network settings: \textbf{LAN} (10~Gbps, 0.2~ms RTT), \textbf{WAN-100M} (100~Mbps, 40~ms RTT), and \textbf{WAN-50M} (50~Mbps, 80~ms RTT). Each party runs with 8 threads unless noted otherwise. For the core $n=2^{16}$ online comparison across LAN, WAN-100M, and WAN-50M, we execute 10 independent trials per configuration and report the median and interquartile range (IQR), alongside peak resident memory.

\paragraph{Comparison Baselines}
We compile and evaluate three open-source protocols in the same two-container environment, complemented by published communication figures for SH-DOPRF~\cite{sh}; all malicious baselines target 128-bit computational and 40-bit statistical security (communication volumes report decimal KB/MB/GB, whereas host/container memory limits and resident memory use binary MiB/GiB):
\begin{itemize}[leftmargin=*,nosep]
  \item \textbf{McPSI~\cite{yang} (PETS'25):} Official C++ implementation evaluated over our LAN and WAN profiles at $n\in\{2^{10},2^{12},2^{14},2^{16}\}$. Note that McPSI achieves fairness within its SPDZ architecture while exposing $|X\cap Y|$ and dropping input order, whereas \ScalePSI proves standard malicious security with abort while hiding $|X\cap Y|$ and preserving input order. At $n=2^{16}$, online timings for both \ScalePSI and McPSI measure the isolated online phase across 10 trials under identical network profiles; full preprocessing and peak RSS are measured across all four set sizes (at $n=2^{16}$, McPSI's offline correlation cache exceeded our 9.7~GiB container memory limit).
  \item \textbf{VOLE-PSI~\cite{rs} (EUROCRYPT'21):} Official Circuit-PSI implementation evaluated over our identical two-container TCP LAN and WAN profiles (10 trials each, 8 threads per party) as a semi-honest, unauthenticated reference baseline.
  \item \textbf{MP-SPDZ MASCOT~\cite{mascot,mpspdz} (CCS'16/20):} Generic malicious two-party oblivious radix sort and threshold circuit over a 128-bit field with 32-bit keys, executed at $n\in\{64,128,1024\}$ as a cost reference for generic cardinality-hiding 2PC; at $n=128$, isolated online LAN and WAN latencies are measured using file-based preprocessing.
  \item \textbf{SH-DOPRF~\cite{sh} (ACM~CCS'26):} Bidirectional communication figures taken from~\cite[Table~1]{sh} (public source code is currently unavailable).
\end{itemize}

\subsection{Protocol Costs}

Table~\ref{tab:cost} reports bidirectional protocol-layer communication and wall-clock runtimes from a single unified dealer-free execution at $n=2^{16}$ on LAN. Complete preprocessing finishes in \textbf{137.05~s} (dominated by generating the $ND$-entry mixed-product table in 132.43~s), followed immediately by a \textbf{1.97~s} cold online join and a \textbf{118.7~ms} downstream threshold circuit, with peak resident memory of 2.81~GiB (Alice) and 2.58~GiB (Bob). As in SPDZ, MASCOT, McPSI, and SH-DOPRF, preprocessing is independent of $X$ and $Y$, targeting latency-critical online deployments that precompute correlations during off-peak intervals and execute the 14.87~MB online join on demand.

Streaming Stage~2 window expansions directly into Stage~3 product builders via batched message exchanges reduces actual offline wire traffic from 4.57~GB to 3.81~GB (we conservatively report the full 4.57~GB standalone schedule when comparing offline communication against SH-DOPRF). Online communication remains 14.87~MB (226.9~B/item), with Stage~5 accounting for 61.6\% (9.16~MB), Stage~7 for 21.4\% (3.19~MB), and the three degree-34 consistency proofs for 2.7\% (397.3~KB).

\begin{figure*}[t]
  \centering
  \includegraphics[width=0.88\textwidth]{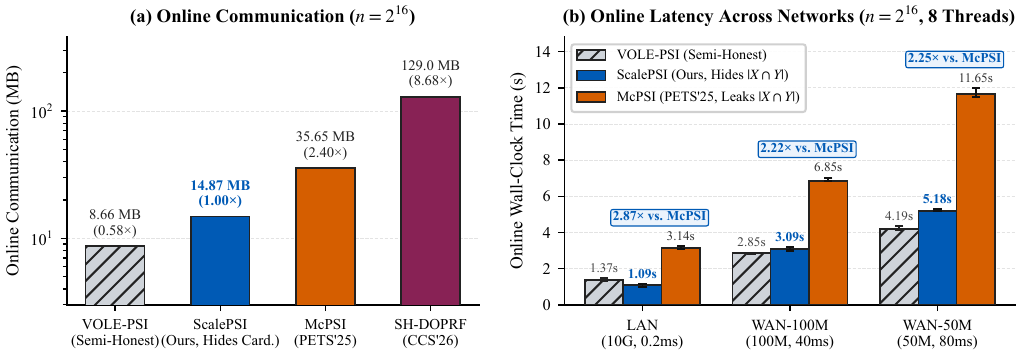}
  \caption{Comparison at $n=2^{16}$ (8 threads per party): (a) bidirectional online communication, and (b) 10-trial median online wall-clock time (error bars show IQR) across LAN, WAN-100M, and WAN-50M.}\label{fig:sota}
  \Description{Two-panel bar chart comparing online communication and 10-trial median LAN/WAN-100M/WAN-50M online latency with IQR error bars at n=65536 across VOLE-PSI, ScalePSI, McPSI, and SH-DOPRF.}
\end{figure*}

\subsection{Comparison with State-of-the-Art Protocols}

\begin{figure*}[t]
  \centering
  \includegraphics[width=0.90\textwidth]{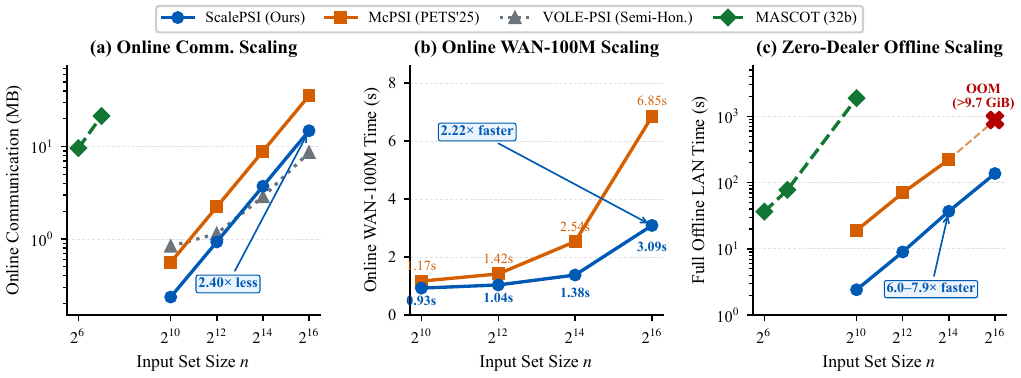}
  \caption{Scaling across $n\in\{2^{10},2^{12},2^{14},2^{16}\}$: (a) online communication, (b) WAN-100M online runtime, and (c) full dealer-free offline LAN runtime.}\label{fig:scaling}
  \Description{Three-panel scaling plots from n=1024 to 65536 comparing ScalePSI, McPSI, VOLE-PSI, and MASCOT on online communication, WAN-100M latency, and full offline LAN runtime.}
\end{figure*}

Tables~\ref{tab:sota_compare} and~\ref{tab:scaling_sota} together with Figs.~\ref{fig:sota} and~\ref{fig:scaling} compare \ScalePSI against prior protocols across networks and set sizes.

\begin{table}[t]
\centering\footnotesize
\caption{Multi-scale comparison of \ScalePSI and McPSI~\cite{yang} (PETS'25) across $n\in\{2^{10},\ldots,2^{16}\}$ (offline LAN time, peak RSS in GiB of the larger party, decimal MB online communication, and WAN-100M online runtime).}\label{tab:scaling_sota}
\setlength{\tabcolsep}{2.0pt}
\begin{tabular*}{\linewidth}{@{\extracolsep{\fill}}rrrrrrrrr@{}}
\toprule
 & \multicolumn{4}{c}{McPSI (Leaks $|X\cap Y|$)} & \multicolumn{4}{c}{\textbf{\ScalePSI (Hides $|X\cap Y|$)}}\\
\cmidrule(lr){2-5}\cmidrule(lr){6-9}
$n$ & Off.(s) & RSS & On.MB & WAN(s) & Off.(s) & RSS & On.MB & WAN(s)\\
\midrule
$2^{10}$ & 19.0 & 2.89~G & 0.56 & 1.17 & \textbf{2.4} & \textbf{0.07~G} & \textbf{0.24} & \textbf{0.93}\\
$2^{12}$ & 70.0 & 2.86~G & 2.23 & 1.42 & \textbf{9.0} & \textbf{0.18~G} & \textbf{0.93} & \textbf{1.04}\\
$2^{14}$ & 222.6 & 3.28~G & 8.91 & 2.54 & \textbf{37.0} & \textbf{0.71~G} & \textbf{3.73} & \textbf{1.38}\\
$2^{16}$ & OOM & $>$4.9~G & 35.65 & 6.85 & \textbf{137.1} & \textbf{2.81~G} & \textbf{14.87} & \textbf{3.09}\\
\bottomrule
\end{tabular*}
\end{table}

\paragraph{Comparison with Malicious Circuit-PSI (McPSI and SH-DOPRF)}
At $n=2^{16}$, \ScalePSI reduces bidirectional online communication by \textbf{58.3\%} relative to McPSI (14.87 vs.\ 35.65~MB, consistent with the one-direction 17.98~MB reported in~\cite[Table~2]{yang} doubled across both parties) and by \textbf{88.5\%} relative to the published SH-DOPRF result~\cite[Table~1]{sh} (129.0~MB online, 4.07~GB offline). Across 10 independent trials at $n=2^{16}$ (Table~\ref{tab:sota_compare}), \ScalePSI runs \textbf{$2.87\times$ faster} than McPSI on LAN (1.09 vs.\ 3.14~s), \textbf{$2.22\times$ faster} on WAN-100M (3.09 vs.\ 6.85~s), and \textbf{$2.25\times$ faster} on WAN-50M (5.18 vs.\ 11.65~s), with non-overlapping sample ranges across all three networks.

Across $n\in\{2^{10},2^{12},2^{14}\}$, \ScalePSI's dealer-free preprocessing is \textbf{$6.0\times$--$7.9\times$ faster} than McPSI (Table~\ref{tab:scaling_sota}) and $2.5\times$--$24.0\times$ smaller in offline traffic. Peak resident memory in Table~\ref{tab:scaling_sota} explains why McPSI exceeded our 9.7~GiB container memory limit at $n=2^{16}$: McPSI carries a 2.86--2.89~GiB per-party floor already at $n=2^{10}$--$2^{12}$ (rising to 3.28~GiB at $2^{14}$), whereas \ScalePSI scales linearly from 0.07~GiB at $2^{10}$ to 2.81/2.58~GiB at $2^{16}$. Relative to SH-DOPRF, \ScalePSI's standalone offline schedule is $12.2\%$ larger (4.57 vs.\ 4.07~GB; 3.81~GB when batched).

\paragraph{Comparison with Generic Malicious 2PC and Semi-Honest Circuit-PSI}
As a generic malicious 2PC reference for cardinality-hiding PSI, MP-SPDZ MASCOT with oblivious radix sort and 32-bit keys consumes 21.47~MB online across 3,143 rounds (0.63~s LAN, 69.69~s WAN-100M, 134.53~s WAN-50M) and 20.95~GB offline already at $n=128$, growing to 667.34~GB, 1.13M rounds, and 1,889~s on LAN at $n=1{,}024$. Against semi-honest, unauthenticated VOLE-PSI over identical TCP profiles (Table~\ref{tab:sota_compare}), \ScalePSI adds full malicious security, SPDZ-authenticated outputs, and input-order preservation while running \textbf{$1.25\times$ faster on LAN} (1.09 vs.\ 1.37~s) and remaining within $1.08\times$--$1.24\times$ on WAN, while sending less online traffic than VOLE-PSI at $n\in\{2^{10},2^{12}\}$.

\paragraph{Parametric Scaling Beyond $n=2^{16}$}
Keeping the average bucket load fixed at $n/K=64$ ($K=\Theta(n)$), preserving a bucket-overflow bound below $2^{-40.5}$ requires $D$ to grow only logarithmically with $K$: exact binomial tail evaluation gives $D=229$ at $n=2^{16}$, $D=232$ at $n=2^{18}$ ($K=4{,}096$), and $D=234$ at $n=2^{20}$ ($K=16{,}384$). Consequently, the shared-coefficient evaluation requires $O(N+KD)$ online communication and $O(ND)$ preprocessed mixed products, both scaling nearly linearly across this range (while Bene\v{s} routing adds $O(N\log N)$ work). These extrapolations cover evaluation cost and bucket overflow; Theorem~\ref{thm:main} establishes concrete security for the parameter profile in Table~\ref{tab:params}.

\begin{figure*}[t]
  \centering
  \includegraphics[width=0.86\textwidth]{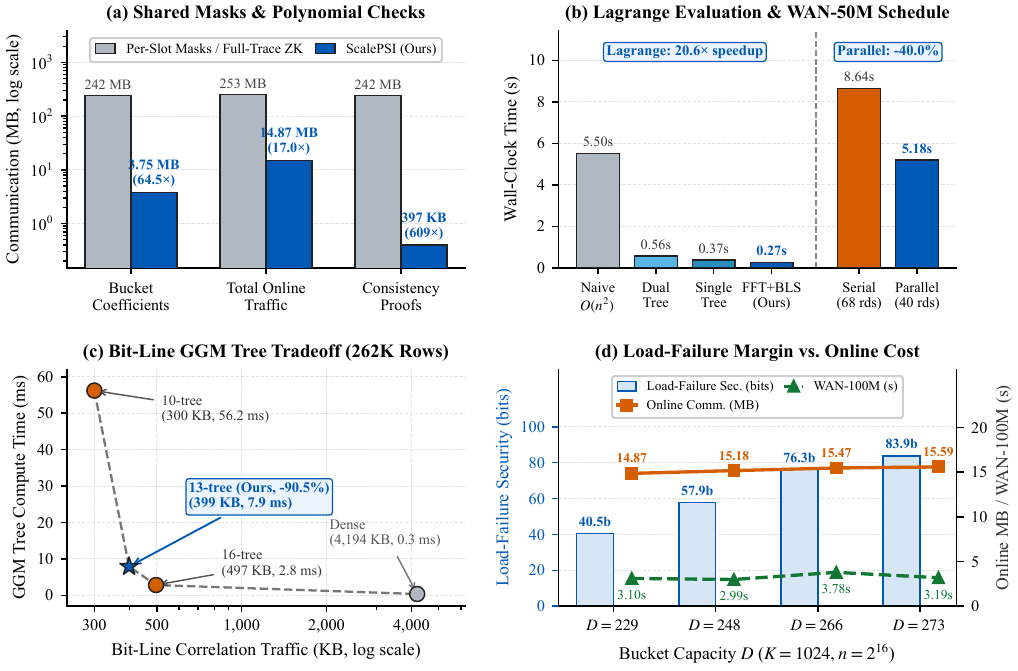}
  \caption{Component-level ablation at $n=2^{16}$ (8 threads per party): (a) shared bucket masks and compact polynomial checks, (b) additive-FFT Lagrange evaluation and parallel WAN-50M scheduling, (c) bit-line GGM tree communication--computation tradeoff, and (d) load-failure security margin ($D\in\{229,\ldots,273\}$) versus online cost.}\label{fig:ablations}
  \Description{Four-panel ablation figure quantifying wire compression, Lagrange subproduct tree and parallel round speedups, bit-line GGM tree Pareto frontier, and statistical security vs online cost.}
\end{figure*}

\subsection{Ablation Study}\label{sec:ablations}

Table~\ref{tab:ablations} and Fig.~\ref{fig:ablations} isolate the effect of each design choice at $n=2^{16}$.

\begin{table}[t]
\centering\footnotesize
\caption{Quantitative impact of core design choices at $n=2^{16}$ (8 threads per party).}\label{tab:ablations}
\setlength{\tabcolsep}{2.2pt}
\begin{tabular*}{\linewidth}{@{\extracolsep{\fill}}llrr@{}}
\toprule
Mechanism & Reference Variant & \ScalePSI & Impact\\
\midrule
Shared bucket masks & Per-slot $ND$ (242.0~MB) & Shared $KD$ (3.75~MB) & \textbf{64.5$\times$} coeff.\\
Polynomial checks & Trace ZK$^\star$ (242.0~MB) & 3 checks (397~KB) & \textbf{609$\times$} proof\\
Parallel schedule & Serial 68 rds (8.64~s) & Parallel 40 rds (5.18~s) & \textbf{-40.0\%} WAN\\
Lagrange \& $L(T)$ & Direct $O(n^2)$ (5.50~s) & FFT+BLS (0.27~s) & \textbf{20.6$\times$} speed\\
Bit-line GGM trees & Dense (4.19~MB) & 13 trees (399~KB) & \textbf{-90.5\%} wire\\
Load-failure margin & $D{=}229$ (40.5b load) & $D{=}273$ (83.9b load) & \textbf{+4.8\%} online\\
\bottomrule
\end{tabular*}
\vspace{1pt}
{\scriptsize $^\star$Analytical communication baseline for gate-by-gate VOLE-ZK~\cite{qs} over $ND=15.12\text{M}$ multiplications (16~B/gate).}
\end{table}

\paragraph{Communication and Proof Compression}
Sharing Bob's masked polynomial coefficients across all 64--65 queries in each bucket compresses coefficient traffic from 242.0~MB ($ND$) to 3.75~MB ($KD$, $64.5\times$) and reduces total online traffic by $17.0\times$ (253.1 to 14.87~MB), while local $ND$ evaluation takes 23.6~ms compared to 21.9~ms with per-slot masks (Fig.~\ref{fig:ablations}(a)). Verifying input and return consistency through three degree-34 polynomial checks consumes 397.3~KB of payload (1,632~B in final responses), an analytical $609\times$ communication reduction relative to gate-by-gate VOLE-ZK~\cite{qs} over all $15.12\text{M}$ evaluation multiplications (242.0~MB).

\paragraph{Online Latency Optimizations}
Fig.~\ref{fig:ablations}(b) isolates both online latency optimizations. For evaluating $L(T)$ and Lagrange weights at $n=2^{16}$, progressing from direct $O(n^2)$ evaluation (5.50~s) to dual subproduct trees (0.56~s), a single shared tree (0.37~s), and our Cantor additive FFT with Bostan--Lecerf--Schost transposed evaluation~\cite{cantor,gaomateer,bls} (0.27~s) delivers a \textbf{$20.6\times$ speedup}; paired with asynchronous Stage~4--5 tree precomputation and in-place zero-test residue buffers, this cuts end-to-end online LAN latency from 4.35~s to 1.09~s. Executing independent directional exchanges in 40 dependency-preserving parallel rounds reduces WAN-50M latency by 40.0\% relative to the 68-round serialized schedule (8.64 to 5.18~s).

\paragraph{Preprocessing Parameters}
For a 262,144-row bit-correlation block (Fig.~\ref{fig:ablations}(c)), 13 punctured GGM trees achieve a favorable trade-off between communication and computation, cutting wire traffic by 90.5\% over dense bit OT (4,194 to 399~KB) while running $7.1\times$ faster than 10 deeper trees (7.9 vs.\ 56.2~ms). Across 262,145 field lines, window caps of 50,000, 131,072, and 262,144 rows (6, 3, and 2 blocks) consume 4.074, 4.003, and 3.979~MB in 185.2, 206.1, and 236.5~ms, validating the 131,072 cap. Finally, Fig.~\ref{fig:ablations}(d) varies bucket capacity $D\in\{229,248,266,273\}$ at $K=1{,}024$: reducing the bucket-overflow bound $2\delta_{\rm load}$ from $2^{-40.5}$ to $2^{-83.9}$ adds only 4.8\% online traffic (14.87 to 15.59~MB) with flat WAN-100M latency; once $D\ge 250$, bucket overflow drops below the remaining cryptographic error terms ($2\cdot 7.986\cdot 10^{-19}$), yielding an overall statistical error bound of approximately $2^{-59.1}$. Increasing $K$ to $2{,}048$ ($D=138$, overflow bound $2^{-39.4}$) reduces Alice's online memory footprint by 20.7\% (1,694 to 1,343~MiB) at a 5.5\% online traffic increase.

\begin{figure*}[t]
  \centering
  \includegraphics[width=0.88\textwidth]{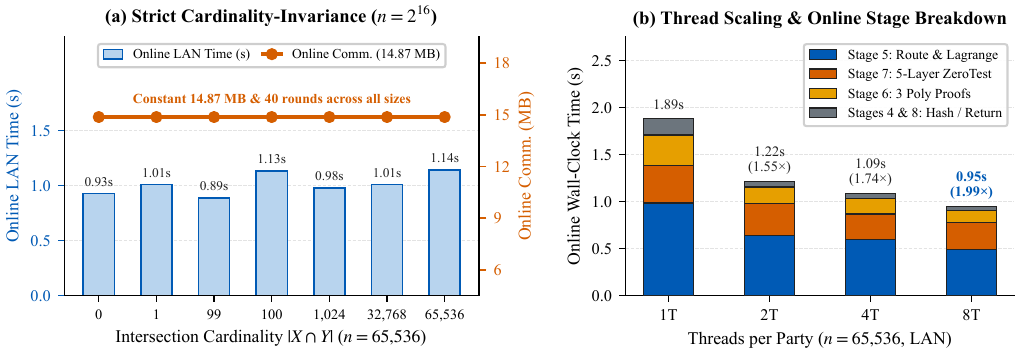}
  \caption{(a) Cardinality-independent online traffic across $|X\cap Y|\in\{0,\ldots,65{,}536\}$ at $n=2^{16}$: online bytes (14.87~MB) and rounds (40) are constant and LAN runtime stays flat. (b) Multi-thread scaling (1--8 threads) and online stage breakdown.}\label{fig:invariance}
  \Description{Two-panel figure showing flat online bytes and latency across intersection sizes from 0 to 65536, and thread scaling from 1 to 8 threads broken down by online stage.}
\end{figure*}

\subsection{Cardinality Privacy and Functional Validation}

\paragraph{Communication Across Intersection Sizes and Threads}
To validate cardinality-independent behavior in our implementation, Fig.~\ref{fig:invariance}(a) sweeps the intersection size across $|X\cap Y|\in\{0,\allowbreak 1,\allowbreak 99,\allowbreak 100,\allowbreak 1024,\allowbreak 32768,\allowbreak 65536\}$ at $n=2^{16}$. Across every cardinality from disjoint to identical sets, online traffic is identically 14,867,800~B, the round count is identically 40, and LAN wall time remains flat between 0.89~s and 1.14~s. Fig.~\ref{fig:invariance}(b) shows scaling from 1 to 8 threads on LAN, reducing online runtime from 1.89~s to 0.95~s ($1.99\times$).

\paragraph{Downstream Authenticated SPDZ Circuits and Integer Semantics}
Although \ScalePSI authenticates shares over $\F_{2^{128}}$ (characteristic 2), both downstream circuits compute exact unsigned integer arithmetic over the SPDZ-authenticated binary match indicators $[f_i^*]\in\{0,1\}$ from~\eqref{eq:out} using Boolean SPDZ Beaver AND gates under $\omega_\A+\omega_\B$ (standard SPDZ binary triples supplied independently of the join's offline table):
\begin{itemize}[leftmargin=*,nosep]
  \item \textbf{Threshold predicate} $\ind\{\sum_{i<n} f_i^*\ge \tau\}$: reduces all $n=65{,}536$ authenticated bits through a 3:2 carry-save adder tree and a 17-bit ripple-carry adder to obtain the exact 17-bit binary cardinality $\sum_i f_i^*\in[0,2^{16}]$, then evaluates a 17-bit binary comparator and opens only the single decision bit (186 rounds total). At $\tau=100$, the circuit outputs 0 for $|X\cap Y|=99$ and 1 for $|X\cap Y|=100$ in \textbf{72--103~ms} on LAN (\textbf{3.79~s} on WAN-100M) with \textbf{45.3~KB} of communication—giving an end-to-end online application runtime (Join + Threshold) of \textbf{1.06--1.09~s} on LAN and \textbf{6.70--6.71~s} on WAN-100M.
  \item \textbf{Row-aligned weighted sum} $\sum_{i<n} w_i f_i^*$: multiplies each 8-bit payload weight $w_i\in[0,255]$ by $[f_i^*]$ in one batched Beaver round and sums all $8n$ partial-product bits via the carry-save adder into an exact 25-bit unsigned integer sum (verified at 16,192 for $|X\cap Y|=128$) in \textbf{221~ms} on LAN (\textbf{3.54~s} on WAN-100M) with \textbf{600.9~KB}—giving an end-to-end online runtime of \textbf{1.08~s} on LAN and \textbf{6.34~s} on WAN-100M.
\end{itemize}

\paragraph{Active Deviation Testing}
We tested ten active deviations spanning all eight stages—corrupting registration audit syndromes, GGM fold/trial/restriction checks, main-table commitments, degree-34 proof responses, zero-test MACs, return-permutation proofs, and refresh seeds. Every deviation aborted immediately at its designated verification check before any output shares were released.

%% file: sections/sec7_conclusion.tex
\section{Conclusion}\label{sec:conclusion}

We presented \ScalePSI, a dedicated two-party maliciously secure Circuit-PSI protocol that hides intersection cardinality while delivering SPDZ-authenticated shares of matched keys and binary match indicators in Alice's original input order. Shared bucket-polynomial masks, three degree-34 consistency checks, and a surviving-mass proof with dual-group smoothing and mixed-height joint projection yield concrete straight-line simulation security under DDH in the PROM, with core lemmas mechanized in Lean~4. At $n=2^{16}$, \ScalePSI sends 14.87~MB online ($58.3\%$ less than McPSI and $88.5\%$ less than SH-DOPRF), achieves a $2.22\times$--$2.87\times$ online speedup over McPSI across LAN and WAN (outperforming semi-honest VOLE-PSI on LAN at 1.09 vs.\ 1.37~s), and completes dealer-free preprocessing $6.0\times$--$7.9\times$ faster across $n\in\{2^{10},2^{12},2^{14}\}$ and within 2.81~GiB peak memory per party at $n=2^{16}$.

%% file: sections/app_proofs.tex
\section{Complete Proofs for Registration and Windows}\label{app:reg}

\subsection{PVW Base OT and Proof of Lemma~\ref{lem:audit}}
Let $P$ be a generator of the prime-order P-256 group of order $\ell$. In each physical direction, sample nonidentity points $h,T_1,T_2$ uniformly. Sender S sends $(B_i,C'_i)=(P^{r_i}T_1^{x_i},h^{r_i}T_2^{x_i})$ for hidden choice $x_i\in\{0,1\}$; receiver R samples $\alpha,\beta\in\mathbb{Z}_\ell$, sends $Z=P^\alpha h^\beta$ and row correction $C_i=P_{i0}+P_{i1}+u$, and derives pads from $(B_i/T_1^b)^\alpha(C'_i/T_2^b)^\beta$ so that the selected pad uses $Z^{r_i}$.

Against corrupt S, set $h=P^\eta$ and test $C'_i/T_2^b=(B_i/T_1^b)^\eta$ before sending $C_i$. Both branches match only if $T_2=T_1^\eta$ (probability $1/(\ell-1)$); on any nonmatching branch, $(\alpha,\beta)\mapsto(\alpha+\eta\beta,b_0\alpha+c_0\beta)$ has determinant $c_0-\eta b_0\ne 0$, leaving the unselected pad uniform conditional on $Z$. Against corrupt R, one DDH switch sets $T_1=P^t,T_2=h^t$ and replaces $r_i$ by $a_i=r_i+tx_i$, hiding $x$ while fixing both candidate rows via $Z^{a_i}$ and $Z^{a_i-t}$ prior to the audit.

\begin{proof}[Proof of Lemma~\ref{lem:audit}]
For each Toeplitz matrix $G=[A\mid I_{80}]$ and adaptive reply $(g,(d_i)_{i<208})$, list passing choices per row (empty rejects). If $r$ rows have fixed choice and $J$ denotes the free rows, passing mass is $2^{-r}$, and free rows satisfy $Ge_i=g$ for pre-challenge branch difference $e_i$. Let $P_*$ count ordered pairs with distinct differences and $C_G$ count pairs colliding under $G$. For any nonzero body difference, pivoting on its first nonzero coordinate solves the 80 Toeplitz seed equations in reverse order, while tail-only differences never collide; hence $\E[C_G]\le 2^{-80}P_*$. When $P_*>0$, let $d$ be $208$ minus the largest equal-difference class size. On heterogeneous $J$, each $i\in J$ has $h_i\ge 1$ distinct partners in $J$, with $d\le r+h_i$, $|J|\ge 2$, $416\le (r+2)|J|$, and $(r+2)(r+1)\le 3\cdot 2^r$. Therefore
\[
  P_* \le 416 d \le (r+2)\sum_{i\in J}(r+h_i) \le 3\cdot 2^r\sum_{i\in J} h_i \le 3\cdot 2^r C_G,
\]
giving expectation $\le 3\cdot 2^{-80}$. Rank loss of $D_0$ on the free columns costs at most $2^{-r}\min(1,2^{128-|J|})\le 2^{-80}$ by the same Toeplitz pivot argument. With common difference $u$, taking intercept matrix $W_*$ (zero branch on free rows and $q_i+x_i u$ on fixed rows) yields $D_0 q = D_0 W_* + (D_0 x)u$ with uniform $D_0 x$ given fixed data. Inducting over all 3,568 audits on unconditioned expectations adds at most $4\cdot 3568\cdot 2^{-80}$.
\end{proof}

\subsection{Field/Bit Block Extraction and Proof of Lemma~\ref{lem:weight}}
In a field block ($31g$ depth-8 trees over $\F_{256}$), let $L(t)=t_{\rm tail}+Rt_{\rm body}$ be the 64-row random $\F_{256}$-linear fold. Given system response $x$ and tree responses $y_i$, feasible holes satisfy $D_i=\{c:L(t_i(c))=y_i+c\,\mathcal{C}(x)_{\ell(i)}\}$. If fewer than 16 distinct evaluation positions across groups admit a feasible pair, every group has at least 16 fixed positions (uniquely fixing its degree-$<16$ codeword), costing $\le q^{-g}$. Otherwise, interpolating slopes $(t_i(c)+t_i(c'))/(c+c')$ at 16 distinct positions defines $a^*$ with $L(a^*)=x$; any disagreeing 17th pair vanishes in $\ker L$ with probability $2^{-512}$, costing at most $(31g\binom{256}{2})^{17}2^{-512}$ over all pre-challenge pairs. Decoding the constant intercepts $t_i(c)+c\mathcal{C}(a^*)_{\ell(i)}$ at 31 points yields verifier columns $M_j+b_j a^*$.

In a bit block ($13g$ trees of depths $(10^{11},9^2)$ with 192 binary fold rows), the set of pre-challenge column differences across all hole pairs and planes has size at most $J_g=1+g\sum_{\nu=1}^{13}d_\nu\binom{2^{d_\nu}}{2}$; folding is injective outside probability $J_g^2 2^{-192}$, forcing a common extracted column $a^*$ or costing $q^{-g}$ when every tree has at most one feasible hole. Against a corrupt verifier, exchanging the two missing leaf vectors for $(A,c)$ leaves body $x$ and sacrificial trial $z$ free under any adaptive matrix $R$, and an erroneous mix $e\ne k_i+b$ injects $(e+b+k_i)z$ into the trial digest.

\begin{proof}[Proof of Lemma~\ref{lem:weight}]
Initialize all key weights $p_i\equiv 1$. At a checking node with passing hole set $S\subseteq F^g$ and density $\rho=|S|/q^g$, the rejection branch has mass $1-\rho$ and emits no mix. On continuation, exchanging the first hole with $e=k_i+b_1$ (or $e=k_i+b_1+ub_2$) multiplies $p_i(k_i)$ by $\ind_S(e+k_i)$ (for $g=1$) or $\E_{t\in F}\ind_S(e+k_i+ut,t)$ (for $g=2$), since for every adaptive continuation $\psi$,
\[
  \E_{b,t,u}\ind_S(b,t)\psi(u,k_i+b+ut)
  = \E_{u,e}\big(\E_t\ind_S(e+k_i+ut,t)\big)\psi(u,e).
\]
This establishes~\eqref{eq:mass} by induction over all leaves, including refusals after the mix. Notice why the product form $\prod_i p_i^h(k_i)$ holds globally across all 1,048 windows: every Stage~2 block and sacrificial check acts on a single anchor key $k_i$ using fresh, disjoint tree holes (never testing a joint predicate across $k_i,k_{i'}$ for $i\ne i'$), and window-boundary translations reindex $k_i\mapsto k_i+f_i$ individually per key. Consequently, each check multiplies only one coordinate factor $p_i^h(k_i)\in[0,1]$, preserving exact factorization across distinct keys. For $g=2$, put $w_u(y)=q^{-2}|\{(b,t)\in S:b+ut=y\}|$. Because $(b,t)\mapsto b+ut$ is universal~\cite{hash}, $\E_u\sum_y(w_u(y)-\rho/q)^2\le\rho(1-1/q)/q^2$; Cauchy--Schwarz bounds the mean half-$L_1$ distance from $\rho/q$ by $1/(2\sqrt{q})$, allowing replacement of the new key factor by constant $\rho$.
\end{proof}

\section{Complete Proofs for Products and Joint Projection}\label{app:prod}

\begin{proof}[Proof of Lemma~\ref{lem:shift}]
Let $\pi_y=\Pr[G(b)=y]$ and $D_y(U,x)=\E_k w(k)(\ind\{G(x+Uk)=y\}-\pi_y)$. For $k\ne k'$, $(x+Uk,x+Uk')$ is uniform over $F^2$, so cross terms vanish and $\E_{U,x}\sum_y D_y^2\le 1/q$. For each $U$, $D_{d(U)}$ has zero mean over $x$; subtracting $1/2$ from the $[0,1]$ score and applying Cauchy--Schwarz yields error $\le 1/(2\sqrt{q})$.
\end{proof}

\begin{proof}[Proof of Lemma~\ref{lem:project}]
Absorb the constant in $d$. First we show that for any additive subgroup $H\subseteq\mathcal{R}$ of density $\delta$, $\Pr_{v,t}[g_v(t)\in H]\le\delta+(1-\delta)/q$. Fixing all other columns, a nonempty first-column section is a coset of a subgroup of density $\delta_0$; its indicator $\phi$ satisfies $\E_{v,t}\phi(vt,t)=\E_{x,t}\phi(x,t)+(\phi(0,0)-\E_x\phi(x,0))/q$. If the section contains $0$, its zero-tail density is at least $\delta_0$ by fiber counting; otherwise the correction is nonpositive. Inducting over columns gives $\delta+(1-\delta)/q$.

Now put $W=\im f$, $J_v=f(\ker P_v)$, and $h=|W|/|J_v|$. Applying the subgroup estimate to $\ker f$ yields $\E_v[h]=|W|\Pr[f(g_v(t))=0]\le 1+(|W|-1)/q$. Given $P_v a=x$, $f(a)$ is uniform on a coset of $J_v$ with every coset occurring equally often. For a reachable target $d(v)$, pick one representative $y\in W$ projecting to it; the half-$L_1$ distance from constant mass on $f(a)=y$ is $(1-1/h)/|W|\le(h-1)/(2|W|)$, whose expectation is $\le 1/(2q)$. All other representatives have mass $\le(|W\cap\ker P_v|-1)/|W|$, with mean $\le q^{-65}$ since any nonzero column with nonzero tail vanishes only for a unique $v_j\in F^{h_j}$ ($h_j\ge 65$).
\end{proof}

\paragraph{Protocol-to-Affine Reduction for the Main Table}
We verify explicitly that the locked Stage~3 main table satisfies every hypothesis of Lemma~\ref{lem:project}. Each bucket uses a dedicated bit block supplying 31 $\F_{256}$ trees per column. Against \emph{corrupt Bob}, any swap bits fix a unique missing hole $c^*$ per tree even for inconsistent encodings; writing the missing leaf as $u+d+x(a)$ (where $u$ is the known leaf sum, $x(a)$ is the $\F_{256}$-encoded byte, and $d=0$ at systematic points) bijects missing bytes with 16 uniform systematic bytes and 15 public corrections per row. Consequently, each weighted tree sum $w+c^*(u+d+x(a))$ is binary affine in $a$, and since the byte-code decoder is binary linear, the entire left share vector $S(a)$ is binary affine in $a$. Global Barrier~1 binds all right scalars $\widehat{b}$ and Bob's single key declaration $\widehat{\kappa}$ before projection directions $v$ are sampled; hence $f(a)=S(a)+a\widehat{b}$ is a fixed binary affine map preceding $v$, while the residual before any left opening is $P_v(S(a)+a\widehat{b})+\widehat{T}^0+UK_R+U(\kappa+\widehat{\kappa})R$. If $\widehat{\kappa}\ne\kappa$, the first affected column has nonzero pad coefficient $U(\kappa+\widehat{\kappa})$, costing at most $2K/q$ across buckets. Global Barrier~2 commits to all left guard offsets, power offsets $p+R$, and corrections $\delta=A+p$ before any right direction $U$ is drawn, and Global Barrier~3 locks all right shares $T^0=T^p+UK_R$ before any left commitment opens. Passing paths therefore satisfy $S'=T'+AB$. To verify the continuation hypothesis $R(v,P_v a)$ of Lemma~\ref{lem:project}, partition all Stage~3 variables for corrupt Bob into four classes: (i)~\emph{fixed before $v$:} Bob's swap bits (fixing holes $c^*$ and $f(a)=S(a)+a\widehat{b}$), right scalars $\widehat{b}$, and $\widehat{\kappa}$; (ii)~\emph{determined by $(v,P_v a)$ and public randomness $(U,\lambda)$:} $A=P_v a$, power offsets $p+R$, corrections $\delta=A+p$, guard opening $z$, and passing right shares $T'=S'+AB$; (iii)~\emph{independent random masks:} commitment salts (hidden until Barrier~3) and unused check-row pads $R$; and (iv)~\emph{honest-only state:} the unprojected tail coordinates of $a$ outside $P_v a$, which enter no committed, opened, or verified message. Hence any continuation depends on $a$ strictly through $(v,P_v a)$, fulfilling Lemma~\ref{lem:project} jointly across all 234,496 columns. Furthermore, given fresh uniform $P_v a$, fixing the data rows solves uniquely for each guard via its coefficient $1$ in $z=\sum_i \lambda^i A_i$, solving $A=\delta+p$ recovers every exponent-$j$ ($j\ge 2$) data row, and solving $p+R$ recovers every pad $R$; at $j=1$ ($\delta=0$ implicit), the data row supplies the root $r_i\in F^*$ (charging zero roots separately at $N/q$), leaving all nonzero roots jointly uniform and independent of every opened correction vector and adversary share. Against \emph{corrupt Alice}, substituting $K_R$ and $E$ cancels the key and leaves $T^p(b)+Ab=\widehat{S}'+UM$ preceding $U$; reindexing $(b,\kappa)\leftrightarrow(B,\kappa)$ applies Lemma~\ref{lem:shift} once globally with $T'=\widehat{S}'+AB$ on passing paths.

\section{Before-Refresh Cut and Concrete Error Budget}\label{app:budget}

\begin{proof}[Proof of Lemma~\ref{lem:cut}]
We define hybrids $\mathcal{H}_0,\ldots,\mathcal{H}_6$ starting from the post-registration real experiment ($\mathcal{H}_0$, with registered correlations drawn from $\mathcal{J}$ and honest input $D$) to a common reference experiment ($\mathcal{H}_6$) independent of $D$ whose live-branch surviving mass factors over a uniform independent honest output key share $\omega_H\in F$ (equivalently, global SPDZ MAC key $W=\omega_H+\omega_C$). Every hybrid step bounds expectations of arbitrary $[0,1]$-valued continuations on \emph{unnormalized surviving mass}—never conditioning on low-probability survival events—so error terms add linearly with zero $1/s$ amplification. Because preprocessing accesses zero honest input bits, any execution aborting before Stage~4 carries identical score in every hybrid.

\emph{Hybrid $\mathcal{H}_1$ (Protected execution and first-error charging).} Replace hidden-target oracle entries by a private table and abort at the scheduled check upon the first forged MAC opening~\eqref{eq:open} or invalid degree-$d$ proof response. Because prior offsets fix the adversary's view before each challenge, every first erroneous residual specifies at most one candidate key (or $d$ roots for a degree-$d$ response), costing at most $r/q$ under~\eqref{eq:mass} since every weight satisfies $p_i^h\le 1$.

\emph{Hybrid $\mathcal{H}_2$ (Window surviving mass and output-key smoothing).} Apply Lemma~\ref{lem:weight} across all 1,048 Stage~2 windows and replace the weight factor of every dual-group ($g=2$) block under the honest output key share $\omega_H$ by its constant survival density $\rho$ (9 blocks for corrupt Alice and 5 for corrupt Bob, totaling $(f_2+b_2)2^{-65}$). Within the unnormalized surviving-mass measure~\eqref{eq:mass}, the $\omega_H$-factor now factors out uniformly across the entire Stage~2 history, and all unused body coordinates remain uniform.

\emph{Hybrid $\mathcal{H}_3$ (Auxiliary banks and main-table decoupling).} Apply Lemma~\ref{lem:shift} to both auxiliary multiplication banks (cost $2\cdot 2^{-65}$). Decompose the corrupt pre-online view as $V_{\rm pre}=(V_{\rm old},V_{\rm new},S_C)$, separating pre-challenge messages $V_{\rm old}$, Stage~3 openings $V_{\rm new}$, and the corrupt party's own product shares $S_C$. Under the three global barriers (Appendix~\ref{app:prod}): against \emph{corrupt Alice}, Alice's share $S_C=\widehat{S}'$ and $V_{\rm old}$ are fixed before $U$ is sampled, while $T'=\widehat{S}'+AB$ is Bob's private share (never sent to Alice); reindexing $(b,\kappa)\leftrightarrow(B,\kappa)$ and applying Lemma~\ref{lem:shift} once globally (cost $m_\A=2^{-65}$) yields $\Pr[V_{\rm new},S_C\mid V_{\rm old},B]=\Pr[V_{\rm new},S_C\mid V_{\rm old}]$ and hence $\mu_{\mathcal{H}_3}(V_{\rm pre}, B) = \mu_{\rm ref}(V_{\rm pre})\, q^{-KD}$. Against \emph{corrupt Bob}, $S'=T'+AB$ is Alice's private share while Bob holds only $S_C=T'$ (locked at Barrier~3) and left openings $V_{\rm new}$; applying the Protocol-to-Affine Reduction and Lemma~\ref{lem:project} globally across all 234,496 columns (cost $m_\B=1/(2q)+q^{-65}$), combined with the Appendix~\ref{app:prod} guard/correction inversion (which absorbs $V_{\rm new}$ via guard, $j\ge 2$ rows, and pads $R$, charging zero roots at $N/q$) and Fisher--Yates sampling of $\sigma\xleftarrow{\$}S_N$ on disjoint coordinates, yields $\Pr[V_{\rm new},S_C\mid V_{\rm old},r,\sigma]=\Pr[V_{\rm new},S_C\mid V_{\rm old}]$ and $\mu_{\mathcal{H}_3}(V_{\rm pre}, r, \sigma) = \mu_{\rm ref}(V_{\rm pre})/((q-1)^N N!)$.

\emph{Hybrid $\mathcal{H}_4$ (Online input, witness, hash quantifiers, and joint coordinate exchange).} Because the honest input $D$ is fixed before the shared hash $L$ is sampled and the extracted corrupt input $x_C^*$ is already locked at Stage~4 via~\eqref{eq:extract} prior to opening $L$'s seeds, Vandermonde full rank makes $L$ jointly uniform on $D$. Although $|X\cup Y|$ may reach $2n$, the proof invokes Vandermonde uniformity exclusively on the single honest set $D$ of size $n$ (never jointly across $X\cup Y$), so $\deg(L)<n$ is strictly sufficient. We therefore charge honest cuckoo placement and bucket-overflow failure under the original hash law ($\delta_{\rm load}^{\rm honest}=\delta_{\rm load}$). Any placement or overflow failure engineered by the corrupt party simply causes a protocol abort ($\mathrm{Abort}_{\rm corrupt}$) permitted by $\I$, contributing zero distinguishing distance. Next, exchange each honest input mask with its low-127-bit offset, and exchange each newly bound witness pad $r$ for $r+v$ within its restricted kernel (or direct-sum hash mask). Starting directly from the factored reference measure $\mu_{\mathcal{H}_3}$: against \emph{corrupt Alice}, since $B$ is uniform and independent of $V_{\rm pre}$ under $\mu_{\mathcal{H}_3}$ and all updated verification columns and degree-34 proof responses $\Pi_{\rm proof}$ are determined by $(V_{\rm pre}, e)$ together with the uniform mask polynomial $(S+c)W(S)$, exchanging $B_{gj}\leftrightarrow e_{gj}=P_{gj}+B_{gj}$ yields the joint view equality $(V_{\rm pre}, e, \Pi_{\rm proof})_P \equiv \mathrm{Sim}(V_{\rm ref}, e)$ independent of Bob's polynomials $P$; against \emph{corrupt Bob}, since $(r,\sigma)$ is jointly uniform and independent of $V_{\rm pre}$ under $\mu_{\mathcal{H}_3}$, exchanging $(r_i,\sigma)\leftrightarrow(z_i/r_i,\pi\circ\sigma^{-1})$ yields the joint view equality $(V_{\rm pre}, u, \tau, \Pi_{\rm proof})_{(X,\pi)} \equiv \mathrm{Sim}(V_{\rm ref}, u, \tau)$ independent of $(X,\pi)$ for every valid placement $\pi$.

\emph{Hybrid $\mathcal{H}_5$ (Five-layer zero test and private return).} In every shared opening of Stage~7 and the final bit opening $c_i=f_i^*+b_i^*$ of Stage~8, exchange the next fresh honest bit mask with the public opened bit and compute the honest frame from the corrupt reference share, preserving carried bits and every online refusal. By Lemma~\ref{lem:bind}, passing Stage~6 and Stage~8 checks enforces valid extracted input $x_C^*$ (fixed at Stage~4 by~\eqref{eq:extract}) and consistent routing outside the polynomial-identity soundness bound.

\emph{Hybrid $\mathcal{H}_6$ (Cross-domain copy independence, key-independent continuation, and joint pre-refresh pair).} Every block under $\omega_H$ had its weight smoothed to a constant in $\mathcal{H}_2$. In Stage~3's cross-domain copy checks (three batches copying the input mask and two return-bit mask components into the SPDZ output domain), each batch binds a fresh single-use common constant $r$ before sampling $\eta$ and verifying the opened combination $y=r+\sum_i\eta^i w_i$ in both domains: inconsistent copies fail outside total polynomial-root error $\le 3n/q$ across all three batches, whereas on consistent copies under $\mathcal{H}_1$, any forged output-domain MAC check is charged as a first error ($\le 1/q$)—both $3n/q$ and the $\mathcal{H}_1$ charge $\le 1/q$ are already absorbed into the ordinary arithmetic/first-error term $2^{20}(16Q+2^{42})/q$ of $\eps_C$—while $y$ is uniformly masked by the fresh constant $r$ (leaving all copied values free) and the honest check digest is computed strictly from corrupt reference residuals, yielding $(V_{\rm copy},C_{\rm copy},\omega_H)\equiv(V_{\rm copy},C_{\rm copy})\times U_F$. Likewise, across Stages~4--8 after $\mathcal{H}_1$, every valid residual is computed from corrupt reference shares and Stage~8 publishes only masked value offsets $(d_i,c_i)$; the honest party retains its own SPDZ MAC-tag shares locally throughout pre-refresh execution, while the corrupted party's shares are determined strictly by its reference preprocessing state and public offsets. Because~\eqref{eq:out} determines the corrupt joint pre-refresh tuple $C_0=(C_{0,f},C_{0,Z})$ strictly from corrupt preprocessed shares and public offsets $(d_i,c_i)$, the post-Stage-2 transition kernel generating all visible messages and $C_0$ satisfies $K(h',C_0\mid h,\omega_H)=K(h',C_0\mid h)$. By the data-processing inequality on unnormalized surviving mass, the $\omega_H$-smoothing from $\mathcal{H}_2$ propagates to $\mathcal{H}_6$, yielding
\[
  (h,\, x_C^*,\, C_0,\, \omega_H)_{\mathrm{real},D}
  \;\approx_{\eps_C}\;
  (h,\, x_C^*,\, C_0,\, \omega_H)_{\mathrm{ref}},
\]
where the reference measure is independent of $D$ and factors as $\mathrm{mass}_{\mathrm{ref}}(h,x_C^*,C_0)\cdot q^{-1}$ over $\omega_H\in F$ (equivalently, over $W=\omega_H+\omega_C$ for fixed $\omega_C$). Every coordinate exchange in $\mathcal{H}_1\text{--}\mathcal{H}_6$ is bijective with prior coordinates fixed; summing all statistical and oracle losses on unnormalized mass yields total distance $\le \eps_C$.
\end{proof}

\paragraph{Refresh Random-Oracle Accounting ($\delta_{\rm end}$).}
The six-record refresh binds both 256-bit seeds via salted domain-separated commitments before opening $(\mathsf{seed}_\A,\mathsf{seed}_\B)$ and expanding $n=65{,}536$ domain-separated 64-byte blocks for $M=(M_f,M_Z)\in\mathcal{T}$. Commitment and confirmation hashing uses at most $Q+4$ queries, while the $n$ expansion blocks act directly as one-time pads and never enter commitment or confirmation digests. Four events bound the distance from an ideal mask: (i) an early query to \emph{any} expansion block before honest opening must guess the same 256-bit honest seed ($\le Q/2^{256}$ jointly, independent of $n$); (ii) a valid late opening by corrupt Bob absent from the RO query log ($\le (Q+4)/2^{256}$); (iii) a commitment/confirmation collision ($\le \binom{Q+4}{2}/2^{256}$); and (iv) a pre-existing RO entry hitting a target expansion address ($\le Q/2^{256}$). All four are enclosed by $\delta_{\rm end}=64(Q+4)^2/2^{256}$; corrupt refusal aborts delivery identically in both worlds.

\paragraph{Exact Concrete Loss Equations}
By Hall's theorem~\cite{hall}, Alice's cuckoo matching fails only if some $i$ buckets ($2\le i<1024$) hold both choices of at least $k_i=64i+\max(0,i-512)+1$ keys (per-key probability $\le p_i=4\lfloor i^2/4\rfloor/1024^2$). Events with $k_i>n$ (all $i\ge 1017$) have probability $0$, while every valid index $2\le i\le 1016$ strictly satisfies $np_i < k_i < n$, so the binomial KL-Chernoff bound applies to every summand and directed outward rounding yields
\[
  \sum_{i=2}^{1016}\binom{1024}{i}\!\left(\frac{np_i}{k_i}\right)^{k_i}\!\left(\frac{n(1-p_i)}{n-k_i}\right)^{n-k_i} < 4.445\cdot 10^{-289},
\]
(enclosed by the $2.577\cdot 10^{-113}$ ledger envelope in our verification scripts); Bob's overflow bound is $1024\Pr[\mathrm{Bin}(n,1/512)\ge 230]<3.201\cdot 10^{-13}$, defining $\delta_{\rm load}$. Let $(f_1,b_1,f_2,b_2)$ count corrupt-holder blocks per group: $(159,68,8,1)$ for Alice and $(84,1646,4,1)$ for Bob. With $N_w=3584$, $m_\A=2^{-65}$, $m_\B=1/(2q)+q^{-65}$, and $\delta_{\rm end}=64(Q+4)^2/2^{256}$:
\begin{align*}
  \eps_{\rm win} &= \sum_{g=1,2}\!\left[\frac{f_g(31g\binom{256}{2})^{17}}{2^{512}} + \frac{b_g J_g^2}{2^{192}} + \frac{f_g+b_g}{q^g}\right] + \frac{f_2+b_2}{2^{65}}\\
  &\quad + \frac{32N_w(Q+2)}{q} + \frac{32N_w(Q+2)^2}{2^{256}},\\
  \delta_{\rm reg} &= 6(0.51)^{1024} + \frac{1}{\ell-1} + \frac{2496Q}{\ell} + \frac{4\cdot 3568}{2^{80}} + \frac{Q}{q} + \frac{32(Q+2^{24})^2}{2^{256}},\\
  \eps_C &= \delta_{\rm load} + \eps_{\rm win} + 2^{-64} + m_C + \frac{2^{20}(16Q+2^{42})}{q} + \frac{64(Q+2^{48})^2}{2^{256}}.
\end{align*}
Table~\ref{tab:loss} summarizes the outward-rounded totals by role.

\begin{table}[ht]
\centering\footnotesize
\caption{Concrete statistical and oracle loss upper bounds (outward rounded) entering Theorem~\ref{thm:main}.}\label{tab:loss}
\begin{tabular*}{\linewidth}{@{\extracolsep{\fill}}lrr@{}}
\toprule
Contribution & Alice corrupt & Bob corrupt\\
\midrule
Window cost $\eps_{\rm win}$ & $2.444\cdot 10^{-19}$ & $1.359\cdot 10^{-19}$\\
Two auxiliary shifts per comparison & $2^{-64}$ & $2^{-64}$\\
Main table per comparison & $2^{-65}$ & $1/(2q)+q^{-65}$\\
Total excluding DDH and both load terms & $7.986\cdot 10^{-19}$ & $5.276\cdot 10^{-19}$\\
Total excluding DDH ($\delta_{\rm reg}+2\eps_C+\delta_{\rm end}$) & $6.402008\cdot 10^{-13}$ & $6.402006\cdot 10^{-13}$\\
\bottomrule
\end{tabular*}
\end{table}

\section{Lean~4 Mechanization and Executable Verification}\label{app:formal}

Our Lean~4.19 development compiles 83 modules and audits 41 declarations relying solely on \texttt{propext}, \texttt{Classical.choice}, and \texttt{Quot.sound}, across five layers matching Sections~\ref{sec:offline}--\ref{sec:security}:
\begin{itemize}[leftmargin=*,nosep]
  \item \textbf{Registration:} \texttt{replaceOne}, \texttt{Chain.cascade}, and \texttt{splitLaw} mechanize audit replacement, continuation induction, and tape splitting (Lemma~\ref{lem:audit}); the P-256 DDH switch and queue indexing remain paper proofs.
  \item \textbf{Windows:} \texttt{Tree.joint}, \texttt{Tree.release}, and \texttt{Tree.plug} mechanize product-weight recursion, dual-group smoothing, and original-mass shifts (Lemma~\ref{lem:weight}); fold extraction and single-key isolation remain paper proofs.
  \item \textbf{Projection:} \texttt{Layout.allColumns} and \texttt{Layout.affineTest} mechanize mixed-height dimensions, collisions, and affine projection (Lemma~\ref{lem:project}); tree decoding and the three barriers linking to the affine model remain paper proofs.
  \item \textbf{Parser \& release:} \texttt{refineProgram} and \texttt{releaseIff} mechanize frame reassembly and confirmation release (Section~\ref{sec:sim}); C++20 correspondence is verified by the executable harness.
  \item \textbf{Composition:} \texttt{End43.core} and \texttt{commonStops} compose the audit chain with the typed simulator bound (Lemma~\ref{lem:cut}, Theorem~\ref{thm:main}); online hybrids and RO accounting appear in Appendix~\ref{app:budget}.
\end{itemize}

The executable harness verifies full protocol dimensions directly: (1) registration replay across 740,896 rows (4 cross-batch identities, 68.9M bitwise equations) and 1,076,816 window cursors; (2) exhaustive $\F_4$ check of Lemma~\ref{lem:weight} over 266,496 positive-mass atoms (smoothing TV $1215/65536<1/4$); (3) full 84,085-frame / 83,909-record receiver traversal (3,568 audits, 1,971 folds/trials, 6 restrictions, 1,024 left openings, 3,415 proofs, 6,848 residual checks); and (4) final delivery over 65,536 pairs across 14 prefix lengths, 24 modified fields, pre-existing RO pages, and late openings.